\documentclass[journal,twoside,web]{ieeecolor}
\usepackage{generic}
\usepackage{cite}
\usepackage{amsmath,amssymb,amsfonts}
\usepackage{algorithmic}
\usepackage{graphicx}
\usepackage{algorithm2e}
\usepackage{hyperref}
\hypersetup{hidelinks=true}
\usepackage{textcomp}
\usepackage{bm}
\usepackage{adjustbox}
\usepackage{multirow}
\usepackage{booktabs}
\usepackage[table]{xcolor}
\definecolor{darkred}{rgb}{0.6, 0.0, 0.0} 
\usepackage{tabularx}
\usepackage{arydshln}

\def\BibTeX{{\rm B\kern-.05em{\sc i\kern-.025em b}\kern-.08em
    T\kern-.1667em\lower.7ex\hbox{E}\kern-.125emX}}
\begin{document}
\title{Radiomics-Driven Diffusion Model and Monte Carlo Compression Sampling for Reliable Medical Image Synthesis}
\author{Jianfeng Zhao, and Shuo Li, \IEEEmembership{Senior Member, IEEE}
\thanks{\textcopyright\ 2025 IEEE. Personal use of this material is permitted. Permission from IEEE must be obtained for all other uses, in any current or future media, including reprinting/republishing this material for advertising or promotional purposes, creating new collective works, for resale or redistribution to servers or lists, or reuse of any copyrighted component of this work in other works. This is the author's accepted manuscript of the article published in IEEE Journal of Biomedical and Health Informatics, DOI: 10.1109/JBHI.2025.3602674.}
\thanks{Jianfeng Zhao is with the School of Biomedical Engineering, Western University, London, ON, Canada (e-mail: jzhao525@uwo.ca). }
\thanks{Shuo Li is with Department of Biomedical Engineering and Department of Computer and Data Science, Case Western Reserve University, Cleveland, OH, USA (Corresponding author, e-mail: shuo.li11@case.edu). }
\thanks{The code will be available at https://github.com/JianfengZhao/Radiomics-driven-Diffusion-Model.}}

\maketitle

\begin{abstract}
Reliable medical image synthesis is crucial for clinical applications and downstream tasks, where high-quality anatomical structure and predictive confidence are essential. Existing studies have made significant progress by embedding prior conditional knowledge, such as conditional images or textual information, to synthesize natural images. However, medical image synthesis remains a challenging task due to: 1) Data scarcity: High-quality medical text prompt are extremely rare and require specialized expertise. 2) Insufficient uncertainty estimation: The uncertainty estimation is critical for evaluating the confidence of reliable medical image synthesis. This paper presents a novel approach for medical image synthesis, driven by radiomics prompts and combined with Monte Carlo Compression Sampling (MCCS) to ensure reliability. For the first time, our method leverages clinically focused radiomics prompts to condition the generation process, guiding the model to produce reliable medical images. Furthermore, the innovative MCCS algorithm employs Monte Carlo methods to randomly select and compress sampling steps within the denoising diffusion implicit models (DDIM), enabling efficient uncertainty quantification. Additionally, we introduce a MambaTrans architecture to model long-range dependencies in medical images and embed prior conditions (e.g., radiomics prompts). Extensive experiments on benchmark medical imaging datasets demonstrate that our approach significantly improves image quality and reliability, outperforming SoTA methods in both qualitative and quantitative evaluations. 

\end{abstract}


\section{Introduction}
\label{sec:intro}
Embedding clinical prompts into medical image synthesis has great potential to enhance the understanding of medical anatomical structures, providing a reliable method for synthesizing medical images. With the successive success of generative adversarial networks (GAN) \cite{goodfellow2014generative} and diffusion model \cite{ho2020denoising} in the field of image synthesis, numerous GAN-based and diffusion model based studies have been attempted for medical image synthesis. Some works have deployed GAN-based models for medical cross-modality synthesis to compensate for the shortcomings of clinical modalities \cite{sharma2019missing}. With the proposal and development of diffusion model, a few studies have utilized diffusion model for cross-modality synthesis \cite{meng2024multi,kim2024adaptive}. Additionally, synthetic medical data has been used to improve downstream tasks \cite{zhao2020tripartite}. However, these existing works for medical image synthesis primarily focus on visual information, neglecting the rich semantic information provided by embedding medical prompt. Inspired by the successes of text-to-image synthesis \cite{saharia2022photorealistic}, embedding prompts as a prior condition for image synthesis \cite{rombach2022high,zhang2023adding}, and integrating paired text-image features in vision language models \cite{shrestha2023medical,xu2022groupvit}, the incorporation of clinical prompts promises to significantly enhance medical image synthesis

\begin{figure*}[t]
\center
\includegraphics[width=0.7\textwidth]{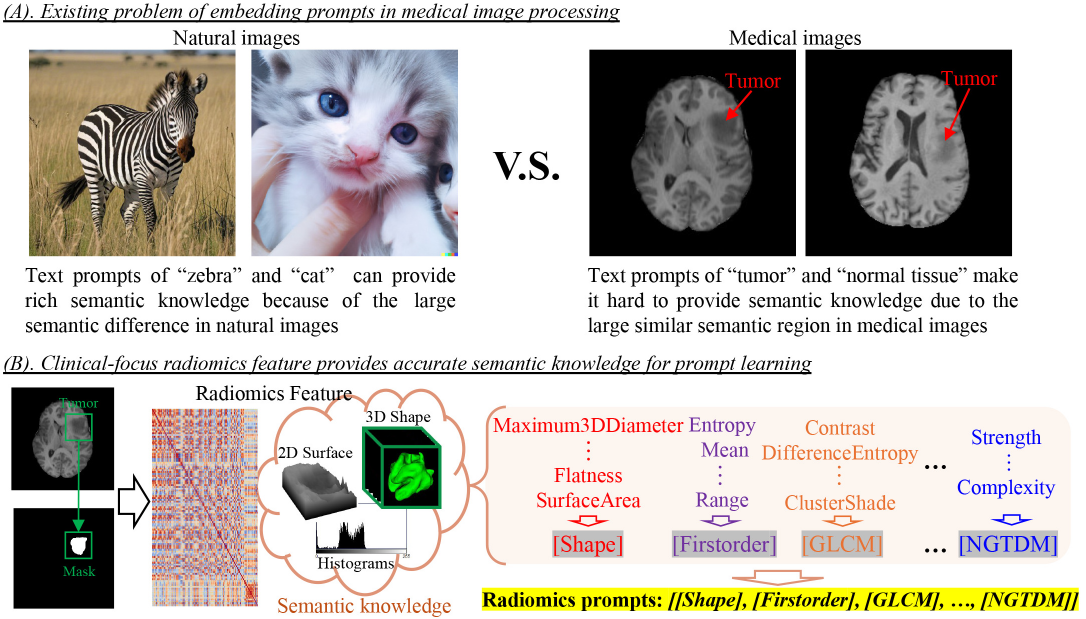}
\caption{(A). Existing medical prompt templates make it hard to provide semantic knowledge like natural text prompts. (B.) Radiomics prompts provide rich and accurate semantic knowledge.}
\label{fig1}
\end{figure*}

Transferring the “text-to-image” pattern from natural image synthesis models to medical image synthesis is still a challenging task due to the significant discrepancies between natural and medical images. Benefiting from the success in the field of natural language processing \cite{devlin2018bert}, language prompt learning has achieved great success in natural image synthesis \cite{radford2021learning}. There has been growing interest in embedding semantic information from prompts into medical vision tasks \cite{liu2023clip,zhao2023clip}. However, few works have attempted to utilize prior knowledge in prompts to guide medical image synthesis. This approach still faces several challenges, as illustrated in Fig.\ref{fig1}(A). Based on the extensive data of natural language and natural images, studies have shown that deep learning is capable of learning accurate semantic knowledge from language prompts. Additionally, the clear distinctions between different classes in natural images make language prompts highly effective for providing semantic knowledge. In contrast, medical image processing is constrained by the scarcity of datasets and the presence of numerous similar regions and features within medical images. Even experienced radiologists sometimes struggle to distinguish lesions from normal tissue. Therefore, while class prompts like {\itshape{zebra}} and {\itshape{cat}} can provide useful semantic knowledge for natural vision tasks, medical prompts like {\itshape{tumor}} and {\itshape{normal tissue}} often fail to be as effective in most cases.

Furthermore, a major limitation in existing medical image synthesis methods is the lack of uncertainty estimation when deploying the diffusion model. Uncertainty estimation is crucial for evaluating the reliability and applicability of synthetic images. It helps identify the confidence level of the generated images, which is essential for improving downstream tasks and making informed clinical decisions. Without proper uncertainty quantification, it is difficult to assess the quality and trustworthiness of the synthesized images, limiting their use in clinical practice. Using Monte Carlo techniques \cite{metropolis1949monte,gal2016dropout} for uncertainty prediction offers significant advantages, such as providing a robust measure of confidence intervals for synthetic images, which can be critical for their acceptance and use in downstream environments. However, Monte Carlo techniques for uncertainty estimation involve generating multiple samples, which inherently increases computational time. This is particularly problematic when combined with diffusion models, which are already time-consuming due to their iterative nature. Thus, effectively predicting uncertainty using Monte Carlo methods in diffusion models while maintaining fast sampling speeds remains a significant challenge.

Embedding radiomics features for accurate prior knowledge and employing Monte Carlo techniques to compress sampling steps within the diffusion model for uncertainty estimation is expected to ensure reliable medical image synthesis. Clinically, radiomics feature emerged to accurately characterize tumors \cite{lambin2017radiomics}. It consists of a set of representative features such as shape, gray level co-occurrence matrix (GLCM), neighboring gray tone difference matrix (NGTDM), etc., which have been widely used in clinical tumor diagnosis \cite{bera2022predicting}. As shown in Fig.\ref{fig1}(B), clinical-focused radiomics prompts undoubtedly provide accurate semantic knowledge for medical prompt learning. Our basic assumption is that developing radiomics prompts can supply prior semantic knowledge for reliable medical image synthesis, thereby enhancing the clinical value of synthetic medical images for diagnosis and expanding medical datasets to improve downstream tasks. Additionally, if the Monte Carlo methods can be applied to the denoising diffusion implicit model (DDIM) \cite{song2020denoising} avoiding large sampling steps, it holds the potential to maintain fast sampling speeds while predicting uncertainty, thereby ensuring the reliability and robustness of the synthetic images in clinical applications.

In this study, we introduce the {\textbf{R}}adiomics-D{\textbf{riven}} {\textbf{M}}onte {\textbf{C}}arlo {\textbf{D}}iffusion {\textbf{M}}odel ({\textbf{Riven-MCDM}}), a novel approach to medical image synthesis that leverages radiomics prompts and Monte Carlo compression sampling (MCCS) to ensure reliability and efficiency. For the first time, our method integrates clinically-focused radiomics prompts to condition the generation process, guiding the model to produce anatomically accurate medical images. The innovative MCCS algorithm applies Monte Carlo methods within the DDIM framework to randomly select and compress sampling steps, enabling efficient uncertainty quantification while maintaining fast sampling speeds. Additionally, we introduce a MambaTrans architecture to model long-range dependencies in medical images and embedding prior conditions (e.g., radiomics prompts and conditional image).  It connects the vision Mamba block to the UNet backbone \cite{ronneberger2015u} and employs a transformer-based cross-attention layer. To summarize, our contributions are:

\begin{itemize}
\item For the first time, we propose clinically-focused radiomics prompts to condition the image generation process, providing accurate and semantically rich prior knowledge for medical image synthesis.
\item We introduce an innovative MCCS algorithm that applies Monte Carlo methods within the DDIM framework to randomly select and compress sampling steps. This ensures efficient uncertainty quantification while maintaining fast sampling speeds of diffusion model.
\item We explored the vision Mamba advantages over the Swin Transformer and 3D convolution for medical feature encoding and introduced MambaTrans, which captures long-range dependencies and models paired image-prompt conditions with a cross-attention layer.
\item Extensive experiments on benchmark medical imaging datasets demonstrate that Riven-MCDM improves quality and reliability for medical image synthesis, outperforming state-of-the-art methods.
\end{itemize}

\begin{figure*}[ht]
\center
\includegraphics[width=0.98\textwidth]{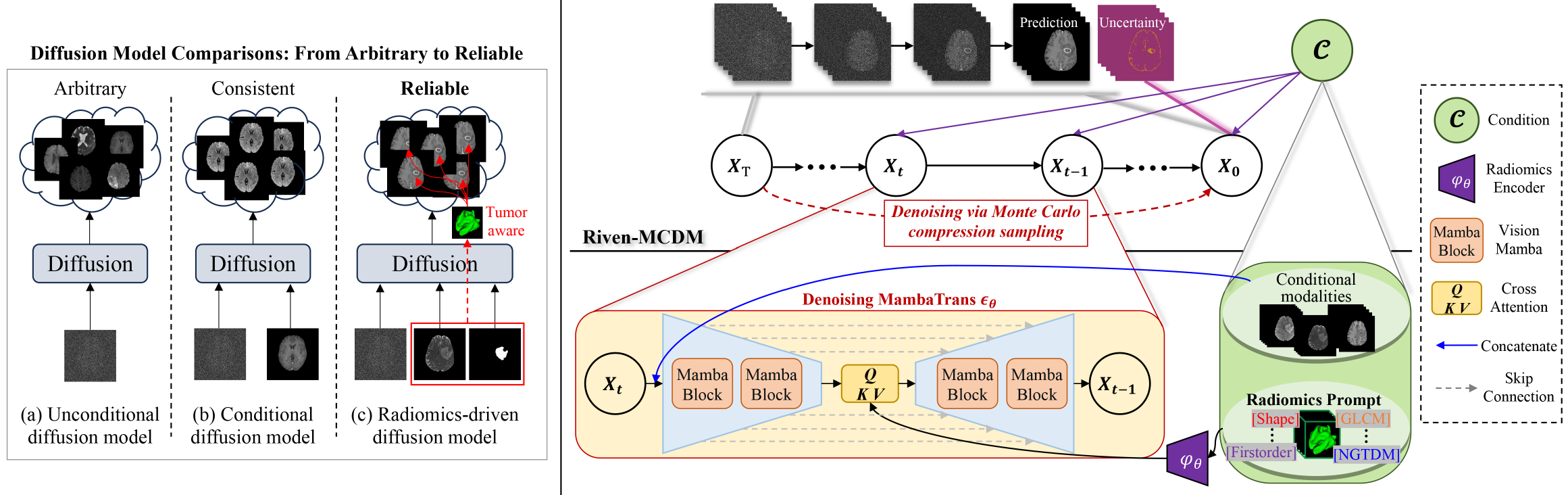}
\caption{The left image illustrates the pipeline of diffusion model comparisons, ranging from arbitrary to reliable. The right image presents our proposed Riven-MCDM, conditioned using clinical-focused radiomics prompts and conditional modalities. We introduce MCCS for uncertainty estimation and incorporate MambaTrans into the UNet to embed conditions and facilitate denoising.}
\label{fig2}
\end{figure*}

\section{Related work}

\subsection{Diffusion model}
Diffusion model \cite{ho2020denoising,sohl2015deep} has been extensively explored for image synthesis in the literature. According to the conditioning mechanisms, these studies can be broadly divided into text-to-image \cite{avrahami2022blended}, image-to-image \cite{saharia2022palette}, vision-language to image \cite{rombach2022high}. Diffusion model has been widely used and achieved advanced performance on image synthesis tasks. Most of the previous related works of diffusion model adopted UNet backbone in work \cite{ho2020denoising} and some of them incorporated transformer into UNet backbone. Most recently, Mamba \cite{gu2023mamba} shows encouraging performance to capture long-range dependence relationships. Through deploying Mamba to the vision field, few works achieved promising results in vision tasks \cite{liu2024vmamba,zhu2024vision}. There has been a trend connecting Mamba block to UNet, advancing compared to traditional UNet and transformer-based UNet \cite{ma2024u,xing2024segmamba}.

\subsection{Conditional medical image synthesis}
Conditional medical image synthesis has gained significant attention in recent years, driven by the need for missing modality synthesis, accelerating MRI sampling, and expanding medical image datasets. Conditional diffusion model also gains increasing attention for medical image synthesis \cite{kazerouni2023diffusion,zhao2024center}. According to the task, these works can be divided into missing modality synthesis \cite{meng2024multi}, medical image reconstruction (e.g., low-dose to high-dose medical image \cite{pan2023full}, undersampled MRI to fully-sampled MRI reconstruction \cite{peng2022towards}, etc.), and expanding medical dataset for downstream tasks \cite{pan20232d,zhao2020tripartite}. However, the success of embedding text information in natural image synthesis has not yet been applied to the field of medical images. While a few recent studies have attempted to explore text-prompt-based methods for medical image generation, clinically meaningful and patient-specific prompt integration remains largely unaddressed. For instance, Chen et al. \cite{chen2024medical} proposed a diffusion-based synthesis framework that aligns medical images with fine-grained textual descriptions using anatomy-pathology prompting. Similarly, Hamamci et al. \cite{hamamci2024generatect} introduced GenerateCT, a model capable of generating 3D chest CT volumes conditioned on free-form medical text prompts. However, these approaches often rely on handcrafted or generic textual inputs, which lack precise lesion-level semantics. In contrast, our radiomics-driven prompts provide structured, quantitative features derived directly from each lesion region, enabling clinically grounded and patient-specific synthesis, which is described in Fig.\ref{fig1}(A). There is no work exploring transferring clinical-focus radiomics prompts to reliable medical images.

\subsection{Radiomics feature for medical image analysis}
Radiomics features, clinical focus representative features, have been widely used for tumor representation and clinical diagnosis \cite{lambin2017radiomics}. With the development of AI-based diagnosis, some works have explored to integrate deep semantic features yielded by deep neural networks and radiomics feature for enhancing the tumor representation \cite{kocher2020applications}.  The structure of the radiomics feature is shown in Fig.\ref{fig1}(B). Besides providing accurate semantic prior knowledge, radiomics features have a natural advantage in performing positional encoding. With a recent trend of prompt learning in the medical vision language model, radiomics-driven prompts have great potential to replace natural language for medical image processing.

\section{Methods}

To make up for the drawbacks of deploying text prompts for medical image synthesis, we observe that the clinical focus radiomics feature provides an effective way for medical prompt embedding. The designed radiomics-driven prompts not only contain rich semantic information but also enable the deployment of positional encoding for modeling. As shown in Fig.\ref{fig2}, to lower the computational demands of diffusion model training while retaining the capability to accept multi-modal prior conditions (i.e., a 1D radiomics-driven prompt and a 2D conditional image), we propose a hybrid architecture named MambaTrans, which combines vision Mamba blocks with transformer-based cross-attention. MambaTrans keeps the ability to capture long-range dependencies in vision Mamba block and the flexibility of processing multi-modal conditioning inputs. Additionally, MCCS is introduced to further improve reliable medical image synthesis and fasten diffusion model sampling. The details of Riven-MCDM are organized into four parts: (1) Preliminaries of diffusion model; (2) Conditioning with image and radiomics prompt; (3) Algorithms of MCCS for uncertainty quantification and sampling compression; and (4) Mechanisms of vision Mamba and cross-attention in MambaTrans.

\subsection{Preliminaries}
{\textbf{Diffusion model:}}
Generative method diffusion model \cite{ho2020denoising,sohl2015deep} denotes the form of $p_{\theta}(\bm{\mathrm{x}}_0) := \int p_{\theta}(\bm{\mathrm{x}}_{0:T})\mathrm{d}\bm{\mathrm{x}}_{1:T}$, where $\bm{\mathrm{x}}_1, ..., \bm{\mathrm{x}}_T$ represent latents with the same dimensionality as the data $\bm{\mathrm{x}}_0 \sim q(\bm{\mathrm{x}}_0)$. The joint distribution $p_{\theta}(\bm{\mathrm{x}}_{0:T})$ in reverse process of denoising can be defined as a Markov chain with learned Gaussian transitions starting from $p(\bm{\mathrm{x}}_{T}) = \mathcal{N}(\bm{\mathrm{x}}_{T};\bm{0}, \bm{\mathrm{I}})$:
\begin{equation}\label{eq1}
\begin{aligned}
p_{\theta}(\bm{\mathrm{x}}_{t-1}|\bm{\mathrm{x}}_t) &:= \mathcal{N}(\bm{\mathrm{x}}_{t-1};\mu_\theta(\bm{\mathrm{x}}_{t}, t),\sigma_{t}^{2}\bm{\mathrm{I}}), \ \ p_{\theta}(\bm{\mathrm{x}}_{0:T}) \\
&:= p(\bm{\mathrm{x}}_{T})\prod_{t=1}^{T}p_{\theta}(\bm{\mathrm{x}}_{t-1}|\bm{\mathrm{x}}_{t})
\end{aligned}
\end{equation}
where $\mu_\theta$ is the estimated mean yielded by a neural network parameterized by $\theta$. The approximate posterior $q(\bm{\mathrm{x}}_{1:T}|\bm{\mathrm{x}}_{0})$ in the forward diffusion process is a Markov Chain that involves the gradual addition of Gaussian noise to convert the data distribution to the noise distribution according to the variance schedule $\beta_1$, ..., $\beta_T$:
\begin{equation}\label{eq2}
\begin{aligned}
q(\bm{\mathrm{x}}_{t}|\bm{\mathrm{x}}_{t-1}) &:= \mathcal{N}(\bm{\mathrm{x}}_{t}; \sqrt{1-\beta_{t}}\bm{\mathrm{x}}_{t-1}, \beta_{t}\bm{\mathrm{I}}), \\ 
 q(\bm{\mathrm{x}}_{t}|\bm{\mathrm{x}}_{0}) &= \mathcal{N}(\bm{\mathrm{x}}_{t}; \sqrt{{\bar\alpha_t}}\bm{\mathrm{x}}_{0}, (1-{\bar\alpha_t})\bm{\mathrm{I}})
 \end{aligned}
\end{equation}
where $\alpha_t := 1-\beta_t$ and ${\bar\alpha_t} := \textstyle\prod_{s=1}^{t}\alpha_s$.

\subsection{Conditioning with image and radiomics prompt}
Let us introduce the unconditional generation mechanism first. The unconditional generation $\bm{\mathrm{x}}_{t-1}$ at each step in the traditional diffusion model is obtained by subtracting the predicted noise from the previous $\bm{\mathrm{x}}_{t}$, which as defined in \cite{ho2020denoising}:
\begin{equation}\label{eq3}
\bm{\mathrm{x}}_{t-1} = \frac{1}{\sqrt{\alpha_{t}}}(\bm{\mathrm{x}}_{t} - \frac{1-\alpha_{t}}{\sqrt{1-{\bar\alpha_{t}}}}\epsilon_\theta(\bm{\mathrm{x}}_{t}, t)) + \sigma_{t}\bm{\mathrm{z}}, \ \ \bm{\mathrm{z}} \sim \mathcal{N}(0, \bm{\mathrm{I}})
\end{equation}
where $\epsilon_\theta$ (MambaTrans in this study) is defined as a function approximator intended to predict $\epsilon$ from $\bm{\mathrm{x}}_{t}$. The variance term $\sigma_{t}^{2}$ follows the standard diffusion model formulation \cite{ho2020denoising} and is defined as $\sigma_{t}^{2} = \frac{1-{\bar\alpha_{t-1}}}{1-{\bar\alpha_{t}}}\beta_{t}$, which determines the noise level injected at each step. To perform the conditional generation in Riven-MCDM, the generation $\bm{\mathrm{x}}_{t-1}$ at each step is conditioned by conditional image $\bm{\mathrm{X}}_{C}$ and intermediate representation of radiomics prompts $\varphi_\theta(\bm{\mathrm{R}})$. The conditioning is implemented by concatenating $\bm{\mathrm{x}}_{t}$ and $\bm{\mathrm{X}}_{C}$ along the channel dimension before feature extraction, ensuring both inputs are jointly encoded. The conditioned $\bm{\mathrm{x}}_{t-1}$ can be updated as:
\begin{equation}\label{eq4}
\begin{aligned}
\bm{\mathrm{x}}_{t-1} = \frac{1}{\sqrt{\alpha_{t}}}(\bm{\mathrm{x}}_{t} - \frac{1-\alpha_{t}}{\sqrt{1-{\bar\alpha_{t}}}}\epsilon_\theta(\bm{\mathrm{x}}_{t}, t, \bm{\mathrm{X}}_{C}, \varphi_\theta& (\bm{\mathrm{R}}))) + \sigma_{t}\bm{\mathrm{z}}, \\
&\bm{\mathrm{z}} \sim \mathcal{N}(0, \bm{\mathrm{I}})
\end{aligned}
\end{equation}
where $\bm{\mathrm{R}}$ represents original designed radiomics prompts and $\varphi_\theta$ is a transformer encoder \cite{vaswani2017attention} to project $\bm{\mathrm{R}}$ to an intermediate representation $\varphi_\theta(\bm{\mathrm{R}})$. Based on the condition of paired image-prompt, the Riven-MCDM can be learned via:
\begin{equation}\label{eq5}
L_{Riven-MCDM} = \mathbb{E}_{\bm{\mathrm{x}}_0,{\bm{\mathrm{X}}}_{c},{\bm{\mathrm{R}}},t}[||\epsilon-\epsilon_\theta(\bm{\mathrm{x}}_{t}, t, \bm{\mathrm{X}}_{C}, \varphi_\theta(\bm{\mathrm{R}}))||_2^2]
\end{equation}
where both $\varphi_\theta$ and $\epsilon_\theta$ can be optimized via Eq.\ref{eq5}.

\subsection{Algorithms of MCCS for uncertainty quantification and sampling compression}
Our MCCS efficiently estimates uncertainty by applying Monte Carlo methods within the DDIM framework to randomly select and compress sampling steps. The basic principle of the Monte Carlo technique \cite{metropolis1949monte} is to approximate Bayesian reasoning by generating multiple prediction results through repeated sampling during the inference phase. However, the time loss associated with executing this multiple forward propagation strategy in diffusion model \cite{ho2020denoising} is impractical. Inspired by the work of DDIM \cite{song2020denoising}, we introduce Monte Carlo compression sampling within the DDIM to address this. According to DDIM sampling, the conditioned $\bm{\mathrm{x}}_{\hat{t}_{i,j-1}}$ can be updated to:
\begin{scriptsize}
\begin{equation}
\begin{aligned}
\bm{\mathrm{x}}_{\hat{t}_{i,j-1}} =& \sqrt{\hat\alpha_{\hat{t}_{i,j-1}}} \left( \frac{\bm{\mathrm{x}}_{\hat{t}_{i,j}} - \sqrt{1-\hat\alpha_{\hat{t}_{i,j}}} \epsilon_\theta(\bm{\mathrm{x}}_{\hat{t}_{i,j}}, \hat{t}_{i,j}, \bm{\mathrm{X}}_{C}, \varphi_\theta(\bm{\mathrm{R}}))}{\sqrt{\hat\alpha_{\hat{t}_{i,j}}}} \right) \\
&+ \sqrt{1-\hat\alpha_{\hat{t}_{i,j-1}}} \epsilon_\theta(\bm{\mathrm{x}}_{\hat{t}_{i,j}}, \hat{t}_{i,j-1}, \bm{\mathrm{X}}_{C}, \varphi_\theta(\bm{\mathrm{R}}))
\end{aligned}
\end{equation}
\end{scriptsize}
where $\mathcal{T}_{i,j}=\{\hat{t}_{i,1},\hat{t}_{i,2},\dots,\hat{t}_{i,j}\}$ is an increasing sub-sequence of [1,\dots, T] of length $j$ and $\hat\alpha_{\hat{t}_{i,j}} = \prod_{k=1}^{\hat{t}_{i,j}} (1 - \beta_{k})$. The sampling interval $\Delta \hat{t}_{i}$ is defined as $\frac{T}{j-1}-C<\Delta \hat{t}_{i}<\frac{T}{j-1}+C$ for an approximate equally spaced sampling, $C$ is a constant that controls the sampling interval size. The last step $\hat{t}_{i,j}$ equals total sampling steps in diffusion model $T$ to ensure the complete denoising process and $i=1,2,\ldots,I$ represents the number or index of Monte Carlo sampling. By incorporating MCCS, the final prediction ${\bm{\hat\mathrm{x}}_{0}}$ and the uncertainty estimation $\text{Var}({\bm{\hat\mathrm{x}}_{0}}) $ can be computed as follows::
\begin{equation}
{\bm{\hat\mathrm{x}}_{0}} = \frac{1}{I} \sum_{i=1}^{I} \bm{\mathrm{x}}_{\hat{t}_{i,0}}
\end{equation}
\begin{equation}
\text{Var}({\bm{\hat\mathrm{x}}_{0}}) = \frac{1}{I} \sum_{i=1}^{I} \left( \bm{\mathrm{x}}_{\hat{t}_{i,0}} - {\bm{\hat\mathrm{x}}_{0}} \right)^2
\end{equation}
Where $i$ represents the $i$-th time in multiple Monte Carlo sampling iteration $I$. The mechanism MCCS is shown in Algorithm.\ref{Algorithm1}.

\RestyleAlgo{ruled}
\begin{algorithm}[htbp]
\begin{small}
  \SetAlgoLined  
  \DontPrintSemicolon 
\caption{Monte Carlo Compression Sampling}
\label{Algorithm1}
\textbf{Initialization:} Initialize an empty list $\text{predictions}$\;
\For{$i = 1$ to $I$}{
  $\mathbf{x}_{t} \gets \mathbf{x}_{T}$; $t \gets T$\;
  
  \textbf{Generate dynamic sampling intervals:}\;
  $\Delta \hat{t}_{i} \gets \left\lfloor U\left(\frac{T}{j-1} - C, \frac{T}{j-1} + C\right) \right\rfloor$\;
  Clip $\Delta \hat{t}_{i}$ to ensure all intervals $\geq 1$\;
  $\mathcal{T}_{i} \gets \text{cumsum}\left([0] + \Delta \hat{t}_{i} + \left[T - \sum \Delta \hat{t}_{i}\right]\right)$\;
  
  \ForEach{$t_{s} \in \mathcal{T}_{i}$}{
    $\mathbf{x}_{t} \gets \text{model.step}(\mathbf{x}_{t}, t_{s})$\;
    {$t_{Track} \gets t_{s} - 1$  }\quad \textcolor{gray}{\# Track current time step} \; 
  }
  Append $\mathbf{x}_{t}$ to $\text{predictions}$\;
}
Compute $\hat{\mathbf{x}}_{0} \gets \frac{1}{I} \sum_{i=1}^{I} \mathbf{x}_{t_{i,0}}$\;
Compute $\text{Var}(\hat{\mathbf{x}}_{0}) \gets \frac{1}{I} \sum_{i=1}^{I} \left(\mathbf{x}_{t_{i,0}} - \hat{\mathbf{x}}_{0}\right)^{2}$\;
\Return $\hat{\mathbf{x}}_{0}, \text{Var}(\hat{\mathbf{x}}_{0})$\;
\end{small}
\end{algorithm}

\subsection{MambaTrans for capturing long-range information and modeling paired image-prompt conditions}
\begin{figure}[htbp]
\center
\includegraphics[width=0.49\textwidth]{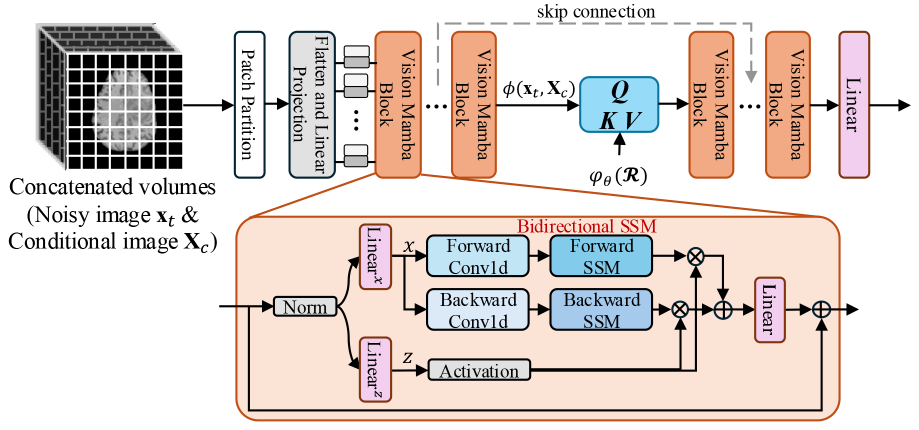}
\caption{Illustration of MambaTrans mechanisms. It mainly contains vision Mamba block and cross-attention layer for image feature extraction and radiomics-prompt embedding.}
\label{fig3}
\end{figure}

The MambaTrans is deployed to model long-range dependencies in medical images and embedding prior conditions (e.g., radiomics prompts). As shown in Fig.\ref{fig3}, it  connects the vision Mamba block to the UNet backbone and employs a transformer-based cross-attention layer.

\begin{figure*}[t]
\center
\includegraphics[width=0.83\textwidth]{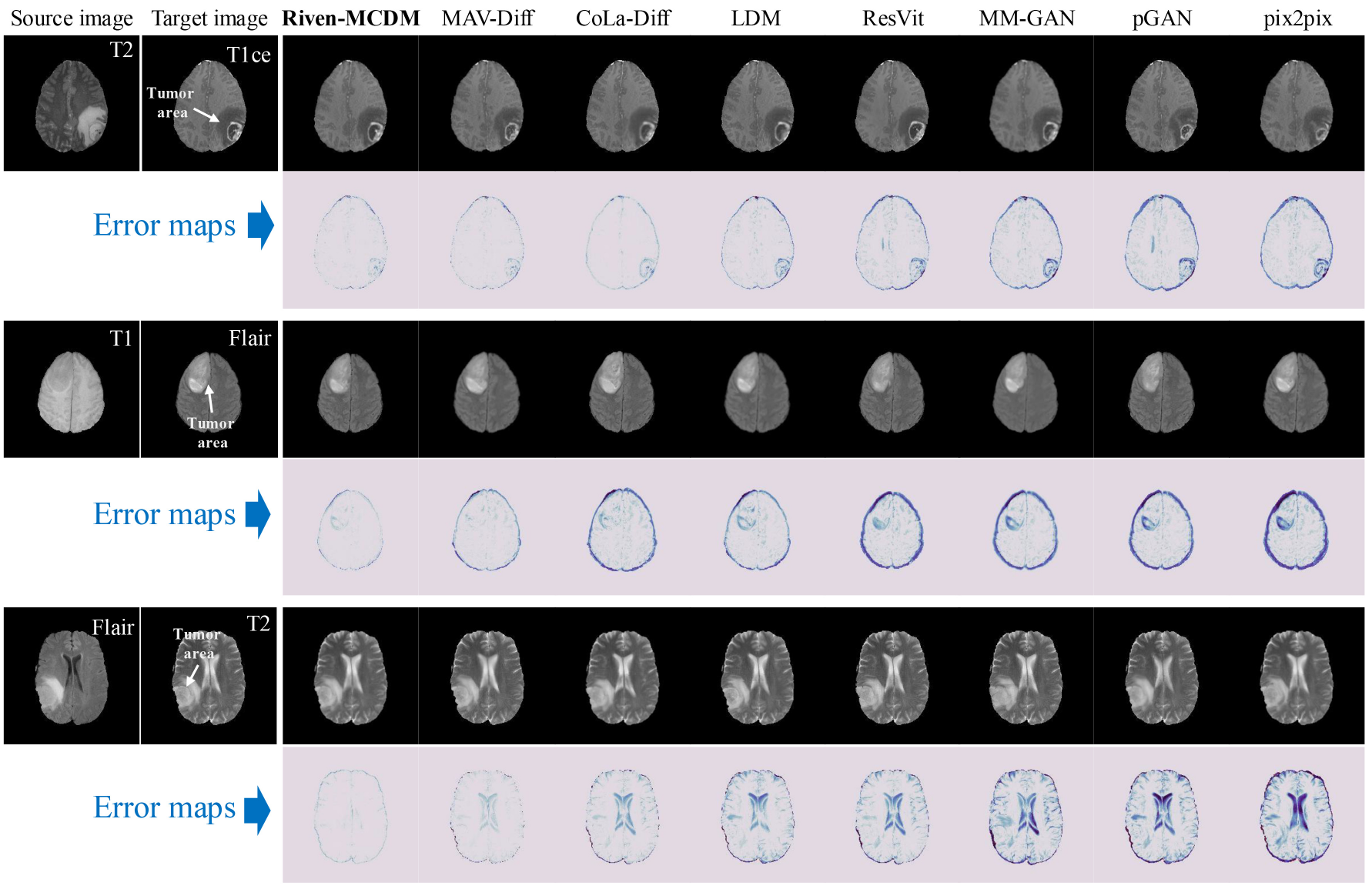}
\caption{Visualized synthesis results for one-to-one cross-modality synthesis on the BraTS 2021 dataset. The error maps measure the error between the synthetic results and ground truth from a visual level. It is clear that Riven-MCDM outperforms other methods, and significantly improves tumor region synthesis.}
\label{fig4}
\end{figure*}

\subsubsection{Vision Mamba} 
Mamba \cite{gu2023mamba}, as a state space model (SSM), aims to map the 1-D function $x(t)\in\mathbb{R}^N$ to response $y(t)\in\mathbb{R}^N$ via a latent stage $h(t)\in\mathbb{R}^N$. This process can be defined as:
\begin{equation}
\begin{aligned}
h'(t)&={\bm{A}}h(t)+{\bm{B}}x(t), \\
y(t)&={\bm{C}}h(t).
\end{aligned}
\end{equation}
where ${\bm{A}}\in\mathbb{R}^{N\times N}$ is evolution parameter and ${\bm{B}}\in\mathbb{R}^{N\times 1}$, ${\bm{C}}\in\mathbb{R}^{1\times N}$ are the projection parameters. In the pursuit of determining the output sequence $y(t)$ at time $t$, finding the analytical solution for obtaining $h(t)$ poses a challenge. On the contrary, real-world data usually appears in discrete rather than continuous forms. As an option, we can discretize the system in the following manner:
\begin{equation}
\begin{aligned}
h_t&= \overline{\bm{A}}h_{t-1}+\overline{\bm{B}}x_t, \\
y_t&={\bm{C}}h_t.
\end{aligned}
\end{equation}
where ${\bm{\overline{A}}}=exp(\Delta\cdot{\bm{A}})$ and ${\bm{\overline{B}}}=exp(\Delta\cdot{\bm{A}})^{-1}(exp(\Delta\cdot{\bm{\overline{A}}})-{\bm{I}})\cdot\Delta{\bm{B}}$ denotes the discretized state parameters and $\Delta$ denotes the step size of discretization.

Inspired by the success of vision transformer \cite{dosovitskiy2020image}, vision Mamba \cite{zhu2024vision} is proposed to capture the long-range dependence with lower computation \& memory pressure. For medical image understanding, it is important to capture the long-range dependence among the complex anatomy structure \cite{chen2021transunet}. Vision Mamba consists of the following parts normalization layer, the linear layer, the bidirectional SSM, the activation layer, and a sum operator. Specifically, similar to the process of layer flattening in transformer-based work \cite{hatamizadeh2022unetr}, we first create a 1D sequence of the concatenated 3D input volume $x_{x_{\text{concat}}}\in{\mathbb{R}^{H\times W\times D\times C}}$ (where where $x_{\text{concat}}$ denotes the channel-wise concatenation of the noisy image $\bm{\mathrm{x}}_{t}$ and the conditional image $\bm{\mathrm{X}}_{C}$; $(H\times W\times D)$ is the 3D volume resolution and $C$ denotes input channels) by dividing it into flattened uniform non-overlapping patches $x_v\in{\mathbb{R}^{N\times(P^3\cdot C)}}$ (where $(P,P,P)$ is the patch resolution and $N=(H\times W\times D)/P^3$ represents the sequence length). After position encoding, the sequence is fed into the normalization layer in vision Mamba block. Next, a parallel linear layer projects the sequence $x$ and $z$. Then, $x$ is processed from forward and backward directions under the algorithm of SSM, and $z$ is used for the final skip connection. After that, the final output will be yielded by adding $z$ to the outputs of bidirectional SSM.

\subsubsection{Cross-attention layer}
Cross-attention layer is implemented to model the paired image-prompt conditions, which relies on the cross-attention mechanism \cite{vaswani2017attention}. Several works have indicated the effectiveness of cross-attention in modeling various input modalities \cite{rombach2022high}, which inspired us to model image condition ${\bm{\mathrm{X}}}_{c}$ and prompt condition $\varphi_\theta(\bm{\mathrm{R}})$ using cross-attention \cite{jaegle2021perceiver}. Specifically, let us define $\phi({\bm{\mathrm{x}}}_t, {\bm{\mathrm{X}}}_{c})$ as the vision input of cross-attention layer and $\varphi_\theta(\bm{\mathrm{R}})$ as the radiomics prompt input of cross-attention layer. Where $\phi({\bm{\mathrm{x}}}_t, {\bm{\mathrm{X}}}_{c})$ represents a latent representation of MambaTrans implementing $\epsilon_\theta$. The algorithm of cross-attention layer can be achieved by the attention mechanism:
\begin{equation}
Attention(\mathrm{Q},\mathrm{K},\mathrm{V})=softmax(\frac{\mathrm{Q}\mathrm{K^T}}{\sqrt{d}})\mathrm{V}
\end{equation}
where $\mathrm{Q}=\mathrm{W}_\mathrm{Q}\cdot{\phi({\bm{\mathrm{x}}}_t, {\bm{\mathrm{X}}}_{c})}$, $\mathrm{K}=\mathrm{W}_\mathrm{K}\cdot{\varphi_\theta(\bm{\mathrm{R}})}$, and $\mathrm{V}=\mathrm{W}_\mathrm{V}\cdot{\varphi_\theta(\bm{\mathrm{R}})}$, and $\mathrm{W}_\mathrm{Q}$, $\mathrm{W}_\mathrm{K}$, and $\mathrm{W}_\mathrm{V}$ are learnable projection matrices \cite{jaegle2021perceiver}. $d$ is a scaling factor that normalizes the dot product between the query and key matrices to stabilize training \cite{vaswani2017attention}.

\section{Experiment}

\begin{figure*}[ht]
\center
\includegraphics[width=0.83\textwidth]{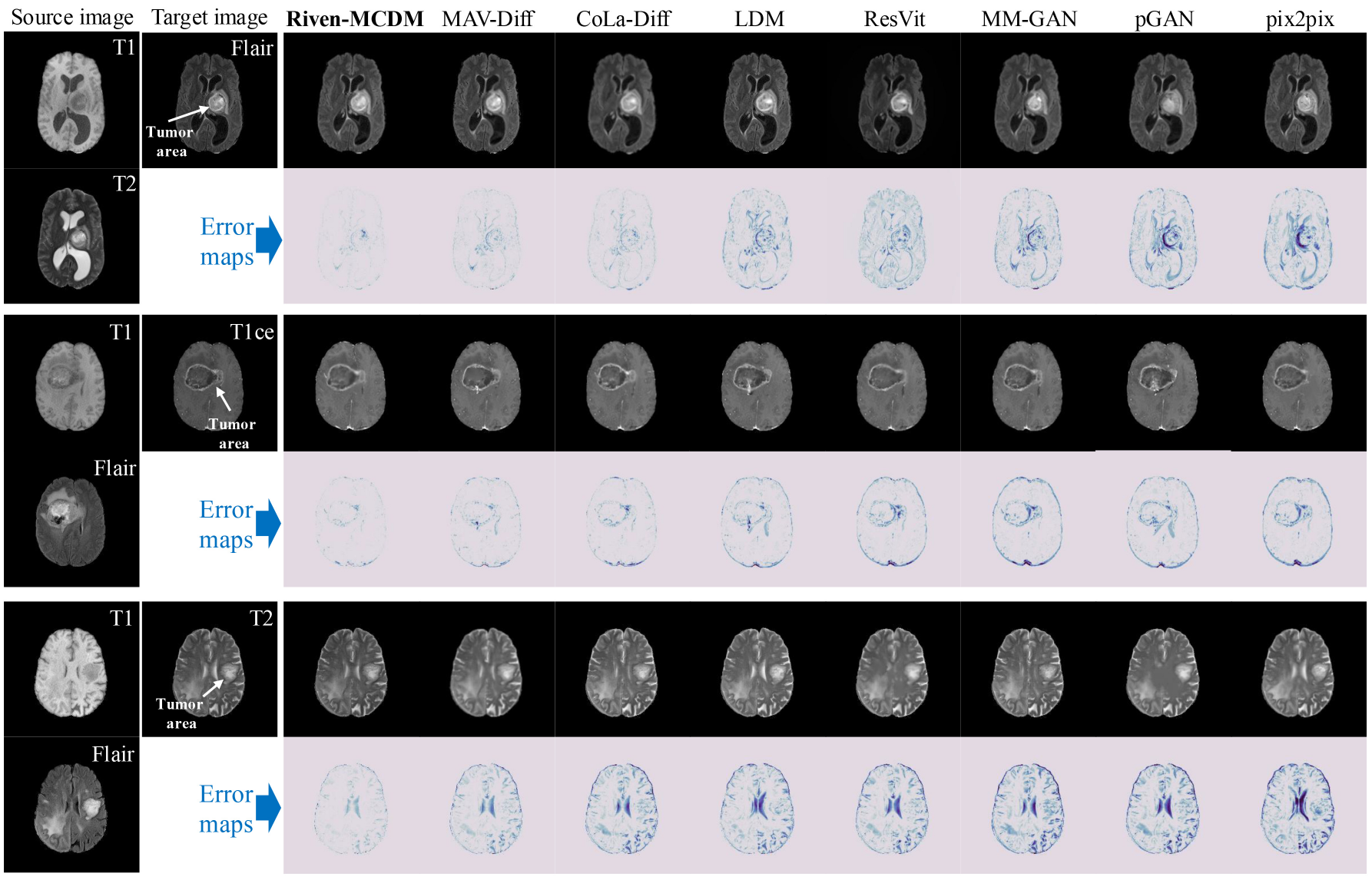}
\caption{Results for many-to-one cross-modality synthesis on the BraTS 2021 dataset. Our Riven-MCDM outperforms the other compared methods, significantly improving tumor region synthesis with the help of radiomics prompts.}
\label{fig5}
\end{figure*}

\subsection{Dataset}
Experiments were conducted on the BraTS 2021 dataset\footnote{http://braintumorsegmentation.org/} \cite{baid2021rsna,menze2014multimodal} and a dataset of paired T1-weighted and T2-weighted MR images at 3T and 7T (3T-7T MRI dataset\footnote{https://
doi.org/10.6084/m9.figshare.c.6485272.v1}) \cite{chen2023paired}.

The subject in \textbf{BraTS 2021} consists of 4 aligned MRI modalities (T1, T2, Flair, and contrast-enhanced T1(T1ce)) and corresponding tumor segmentation mask image. We performed standardized pre-processing on all the sequences before training. Specifically, the first 15 slices and the last 12 slices of each subject were removed to remove redundant information. The size of 3D brain MRI volumes is 240$\times$240$\times$128. The intensity is normalized to the range [-1,1]. This study explores one-to-one MRI synthesis task (e.g., T1$\to$T1ce; T1$\to$Flair; T2$\to$Flair, etc) and many-to-one MRI synthesis task (i.e., T1,T2$\to$Flair; T1,T2$\to$T1ce; T1,T2,Flair$\to$T1ce, etc).

The subject in \textbf{3T-7T MRI dataset} consists of 4 aligned MRI modalities 3T T1, 3T T2, 7T T1, and 7T T2 and corresponding brain annotation mask image. The size of 3D brain MRI volumes is 256$\times$304$\times$308. The intensity is normalized to the range [-1,1]. We explored one-to-one MRI synthesis task (i.e., 3T T1$\to$7T T1, 3T T2$\to$7T T2, 3T T1$\to$3T T2, and 7T T1$\to$7T T2).

\subsection{Implementation details}
We employed five-fold cross-validation for training and testing, selecting the best model from each fold. The total sampling step $T$ for Riven-MCDM during training was set to 1000. For MCCS, the compressed sampling step $j$ and the number of Monte Carlo iterations $i$ were set to 30 and 5, respectively. The constant $C$ was set to 5 to control the sampling interval size. The PyRadiomics library is used to extract radiomics features \footnote{https://pyradiomics.readthedocs.io/}. The 1D radiomics prompt consists of 107 elements, corresponding to the following 7 feature classes, as shown in Table.~\ref{tab:RadiomicsFeatures}. Riven-MCDM was optimized using the Adam optimization algorithm with a default learning rate of 0.0001 and a batch size of 4 per GPU. The training for each type of MRI synthesis task took approximately 1.5 days. All experiments were conducted on four NVIDIA A100 GPUs.

\begin{table}[ht]
\centering
\caption{Overview of Radiomics Feature Classes and Their Counts}
\small 
\begin{tabularx}{\linewidth}{|X|c|}
\hline
\textbf{Feature Class} & \textbf{Number of Features} \\
\hline
First-order statistics & 18 \\
\hdashline
3D shape-based features & 14 \\
\hdashline
Gray Level Co-occurrence Matrix (GLCM) & 24 \\
\hdashline
Gray Level Size Zone Matrix (GLSZM) & 16 \\
\hdashline
Gray Level Run Length Matrix (GLRLM) & 16 \\
\hdashline
Neighbouring Gray Tone Difference Matrix (NGTDM) & 5 \\
\hdashline
Gray Level Dependence Matrix (GLDM) & 14 \\
\hline
\end{tabularx}
\label{tab:RadiomicsFeatures}
\end{table}

\subsection{Comparison result}

We evaluated our Riven-MCDM performance in three medical image synthesis tasks (i.e., one-to-one cross-modality synthesis, many-to-one cross-modality synthesis, and 3T-to-7T MRI synthesis). The Riven-MCDM is compared with seven advanced synthesis methods, including pix2pix \cite{lin2018conditional}, pGAN \cite{dar2019image}, MM-GAN \cite{sharma2019missing}, ResVit \cite{dalmaz2022resvit}, LDM \cite{rombach2022high}, CoLa-Diff \cite{jiang2023cola}, and MAV-Diff \cite{zhu2023make}. Experimental results indicated that Riven-MCDM outperforms the other seven SoTA methods. Under the radiomics prompt condition, visualized results show that Riven-MCDM improves the reliability of the tumor region synthesis.

The computational efficiency of all compared synthesis methods is summarized in Table.\ref{Table_Comput}, including training time, inference time, GPU configurations, and batch size. The training time represents the approximate duration required to train each model on the same dataset. Inference time refers to the average time required per subject during synthesis. All experiments were conducted using NVIDIA A100 GPUs. Notably, diffusion-based methods (LDM, CoLa-Diff, MAV-Diff, and our Riven-MCDM) typically differ in their inference sampling steps. Specifically, LDM uses 250 sampling steps, CoLa-Diff employs 1000 steps, MAV-Diff uses 200 steps, while our proposed Riven-MCDM uses 30 steps (repeated 5 times in parallel), resulting in the shorter inference time listed. These results demonstrate the computational efficiency and practicality of the proposed Riven-MCDM.

\begin{table}[ht]
\centering
\caption{Computational resources comparison of all synthesis methods.}\label{Table_Comput}
\label{tab:resources_comparison}
\begin{adjustbox}{width=\linewidth}
\begin{tabular}{lcccc}
\toprule
\textbf{Method} & \textbf{Training time} & \textbf{Inference time} & \textbf{\# of GPUs} & \textbf{Batch Size} \\ 
\midrule
Pix2pix      & $\sim$0.5 days  & $\sim$5 seconds  & A100 @ 1 & 4 \\
pGAN         & $\sim$0.6 days  & $\sim$6 seconds  & A100 @ 1 & 4 \\
MM-GAN       & $\sim$0.8 days  & $\sim$6 seconds  & A100 @ 1 & 4 \\
ResVit       & $\sim$1 day     & $\sim$8 seconds  & A100 @ 2 & 4 \\
LDM          & $\sim$1.5 days  & $\sim$35 seconds & A100 @ 4 & 4 \\
CoLa-Diff    & $\sim$1.6 days  & $\sim$40 seconds & A100 @ 4 & 4 \\
MAV-Diff     & $\sim$1.6 days  & $\sim$30 seconds & A100 @ 4 & 4 \\
\textbf{Riven-MCDM} & $\sim$1.5 days & $\sim$18 seconds & A100 @ 4 & 4 \\
\bottomrule
\end{tabular}
\end{adjustbox}
\end{table}

\begin{figure*}[t]
\center
\includegraphics[width=\textwidth]{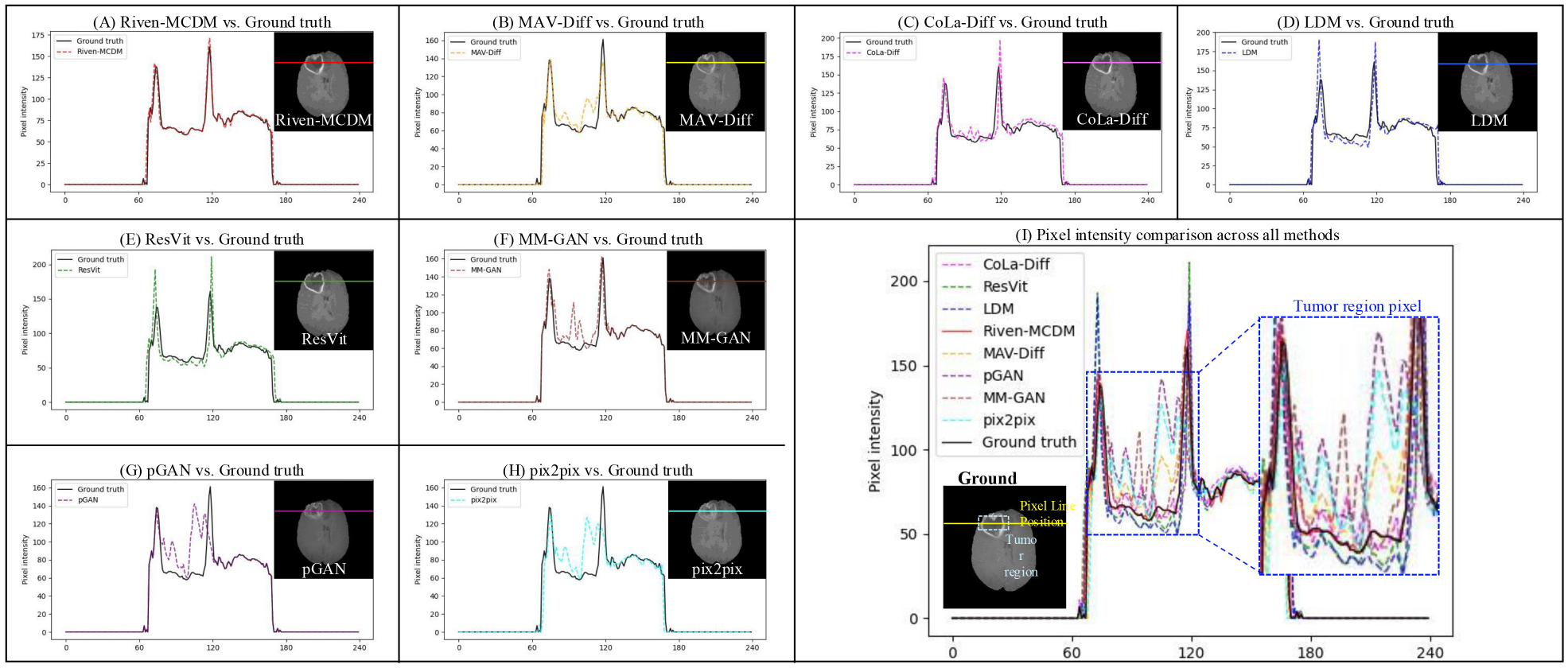}
\caption{The pixel intensity profiles are extracted along a specific line crossing the tumor region. Riven-MCDM (red line) gains highest overlap with ground truth (black line), which highlights our method outperforms other compared approaches, particularly in accurately capturing intensity variations within the tumor area.}
\label{pix_int}
\end{figure*}

\begin{table*}[h]
    \centering
     \caption{Quantitative comparison with SOTA methods concerning one-to-one cross-modality synthesis on the BraTS2021 dataset. The criteria of PSNR and SSIM evaluated the performance and $\pm$ numbers mean the standard deviation.} \label{Table1}
     \begin{adjustbox}{width=0.8\linewidth}
    \begin{tabular}{c| cr |cr| cr| cr| cr} 
\toprule
      \multirow{2}{*}{} & \multicolumn{2}{c|}{T1 $\rightarrow$ Flair} & \multicolumn{2}{c|}{T1 $\rightarrow$ T1ce}  & \multicolumn{2}{c|}{T2 $\rightarrow$ Flair} & \multicolumn{2}{c|}{ Flair $\rightarrow$ T1} & \multicolumn{2}{c}{T2 $\rightarrow$ T1ce} \\ 
                         & PSNR$\uparrow$ & SSIM$\uparrow$ & PSNR$\uparrow$ & SSIM$\uparrow$ & PSNR$\uparrow$ & SSIM$\uparrow$ & PSNR$\uparrow$ & SSIM$\uparrow$ & PSNR$\uparrow$ & SSIM$\uparrow$ \\ \hline
pix2pix&   22.85    &  0.825    &     22.05    & 0.831       &  22.59      &   0.825      &   22.87      &  0.829       &   22.03      & 0.827\\ 
\cite{lin2018conditional} &$\pm$2.28   &    $\pm$0.024    &$\pm$2.61  &$\pm$0.017    &$\pm$2.05  &$\pm$0.016    &$\pm$2.34 &$\pm$0.014    &$\pm$2.72   &$\pm$0.021    \\ \hline
pGAN&   23.03    &0.847    &   22.54      &  0.850      &   23.45     &   0.837      &   23.51      &   0.843      &   22.50      & 0.843\\ 
\cite{dar2019image} &$\pm$2.11    &    $\pm$0.017    &$\pm$2.35   &$\pm$0.015    &$\pm$1.93 &$\pm$0.013    &$\pm$1.95 &$\pm$0.013    &$\pm$2.25  &$\pm$0.017    \\ \hline
MM-GAN&   23.19    & 0.849       &   22.71      &   0.853     &    23.72    &   0.833      &   23.40      &  0.844       &    22.87     & 0.842\\ 
\cite{sharma2019missing} &$\pm$2.03    &    $\pm$0.019    &$\pm$2.11 &$\pm$0.011    &$\pm$1.81 &$\pm$0.014    &$\pm$1.95  &$\pm$0.013    &$\pm$2.08 &$\pm$0.017    \\ \hline
ResVit &     24.23  &  0.851      &  23.50       &    0.849    &   24.61     &   0.841      &  24.18       &    0.852     & 22.95        & 0.849\\ 
\cite{dalmaz2022resvit}&$\pm$1.92    &    $\pm$0.016    &$\pm$2.08 &$\pm$0.012    &$\pm$1.84 &$\pm$0.015    &$\pm$1.75  &$\pm$0.011    &$\pm$2.31  &$\pm$0.015    \\ \hline
LDM&    \textcolor{blue}{25.05}   & \textcolor{blue}{ 0.863}      &  24.07       &  0.861      &   \textcolor{blue}{25.32}     &   0.849      &   \textcolor{blue}{25.22}      &   0.860      &   23.56      & \textcolor{blue}{0.857}\\ 
\cite{rombach2022high} & \textcolor{blue}{$\pm$1.59}    &    \textcolor{blue}{$\pm$0.015}    &$\pm$1.84 &$\pm$0.009    & \textcolor{blue}{$\pm$1.62}  &$\pm$0.012    & \textcolor{blue}{$\pm$1.40}  &$\pm$0.015    &$\pm$1.82 & \textcolor{blue}{$\pm$0.015}    \\ \hline
CoLa-Diff&    24.95   &   0.860     &   24.13      &   0.857     &    25.20    &   \textcolor{blue}{0.855}      &   25.02      &   \textcolor{blue}{0.862}      &   \textcolor{blue}{23.85}      & 0.855\\ 
\cite{jiang2023cola} &$\pm$1.63    &    $\pm$0.018    &$\pm$1.71  &$\pm$0.011    &$\pm$1.60 & \textcolor{blue}{$\pm$0.013}    &$\pm$1.33   &\textcolor{blue}{$\pm$0.012}    & \textcolor{blue}{$\pm$1.75}    &$\pm$0.014    \\ \hline
MAV-Diff&   25.03    &  0.862      &    \textcolor{blue}{24.25}     &    \textcolor{blue}{0.862}    &   25.31     &   0.853      &  25.07       &  0.858       &    23.79     & 0.855\\ 
\cite{zhu2023make} &$\pm$1.67    &    $\pm$0.015    & \textcolor{blue}{$\pm$1.76}  & \textcolor{blue}{$\pm$0.010}    &$\pm$1.55  &$\pm$0.012    &$\pm$1.30 &$\pm$0.012    &$\pm$1.88  &$\pm$0.012    \\ \hline
        \multirow{2}{*}{Riven-MCDM} & \textcolor{darkred}{\textbf{25.68}}  & \textcolor{darkred}{\textbf{0.880}} &  \textcolor{darkred}{\textbf{26.69}} & \textcolor{darkred}{\textbf{0.884}} & \textcolor{darkred}{\textbf{26.73}} & \textcolor{darkred}{\textbf{0.885}} & \textcolor{darkred}{\textbf{26.60}} & \textcolor{darkred}{\textbf{0.884}} & \textcolor{darkred}{\textbf{25.53}} & \textcolor{darkred}{\textbf{0.879}} \\ 
&\textcolor{darkred}{\textbf{$\pm$1.32}}  &  \textcolor{darkred}{\textbf{$\pm$0.012}} &    \textcolor{darkred}{\textbf{$\pm$1.38}}&    \textcolor{darkred}{\textbf{$\pm$0.008}} &   \textcolor{darkred}{\textbf{$\pm$1.28}} &    \textcolor{darkred}{\textbf{$\pm$0.012}} &    \textcolor{darkred}{\textbf{$\pm$1.19}}&    \textcolor{darkred}{\textbf{$\pm$0.010}} &   \textcolor{darkred}{\textbf{$\pm$1.46}} &    \textcolor{darkred}{\textbf{$\pm$ 0.013}}\\
\bottomrule
    \end{tabular}
    \end{adjustbox}
\end{table*}

\begin{table*}[h]
    \centering
     \caption{Quantitative comparison with SOTA methods concerning many-to-one cross-modality synthesis on the BraTS2021 dataset. The criteria of PSNR and SSIM evaluated the performance and $\pm$ numbers mean the standard deviation.} \label{Table2}
\begin{adjustbox}{width=0.8\linewidth}
\begin{tabular}{c| cr| cr| cr | cr | cr } 
\toprule
      \multirow{2}{*}{} & \multicolumn{2}{c|}{T1,T2 $\rightarrow$ Flair} &  \multicolumn{2}{c|}{T1,T2 $\rightarrow$ T1ce} & \multicolumn{2}{c|}{T1,Flair $\rightarrow$ T2} & \multicolumn{2}{c|}{T1,T2,Flair $\rightarrow$ T1ce} & \multicolumn{2}{c}{T1,T2,T1ce $\rightarrow$ Flair} \\ 
                         & PSNR$\uparrow$ & SSIM$\uparrow$ & PSNR$\uparrow$ & SSIM$\uparrow$ & PSNR$\uparrow$ & SSIM$\uparrow$ & PSNR$\uparrow$ & SSIM$\uparrow$ & PSNR$\uparrow$ & SSIM$\uparrow$ \\ \hline
pix2pix&    23.25   &   0.827     &   23.60      &     0.834   &  23.54      &  0.829       & 24.13        &  0.835       & 23.07        & 0.842\\ 
\cite{lin2018conditional}&$\pm$1.52    &    $\pm$0.016   &$\pm$1.38    &$\pm$0.015    &$\pm$1.39    &$\pm$0.016    &$\pm$1.36    &$\pm$0.015   &$\pm$1.46    &$\pm$0.016    \\ \hline
pGAN &  24.03     &   0.846     &   24.21      &  0.853      &  24.30      &   0.842      &   24.97      &    0.857     &  23.86       & 0.853\\ 
\cite{dar2019image}&$\pm$1.51    &    $\pm$0.016    &$\pm$1.36    &$\pm$0.013    &$\pm$1.36    &$\pm$0.014    &$\pm$1.33    &$\pm$0.014    &$\pm$1.45    &$\pm$0.016    \\ \hline
MM-GAN &    24.07   &   0.847     &  24.55       &   0.855     &   24.38     &     0.845    &     25.64    &  0.864       &  24.28       & 0.856\\ 
\cite{sharma2019missing}&$\pm$1.45    &    $\pm$0.014   &$\pm$1.32    &$\pm$0.013    &$\pm$1.37    &$\pm$0.013    &$\pm$1.32    &$\pm$0.011    &$\pm$1.43    &$\pm$0.013    \\ \hline
ResVit &    24.89   & 0.850       &   25.36     &   0.856     &  25.15      &    0.853     &   26.27      &   0.863      &  25.03       & 0.851\\ 
\cite{dalmaz2022resvit}&$\pm$1.46    &    $\pm$0.012    &$\pm$1.35    &$\pm$0.011    &$\pm$1.36    &$\pm$0.014    &$\pm$1.35    &$\pm$0.012    &$\pm$1.38    &$\pm$0.015    \\ \hline
LDM&   25.74    &   0.862     &    26.32     &    0.867    &    25.83    &    0.862     &    \textcolor{blue}{27.09}      &    \textcolor{blue}{0.882}      &   25.80      & 0.862\\ 
\cite{rombach2022high} &$\pm$1.41    &    $\pm$0.011    &$\pm$1.33    &$\pm$0.009    &$\pm$1.34    &$\pm$0.011    & \textcolor{blue}{$\pm$1.27}    &\textcolor{blue}{$\pm$0.009}    &$\pm$1.33    &$\pm$0.013    \\ \hline
CoLa-Diff &   \textcolor{blue}{25.83}   &   \textcolor{blue}{0.871}     &  26.78       &  0.863      &  26.03      &  0.860       &  26.94       &  0.873       &      \textcolor{blue}{26.01}   & 0.860\\ 
\cite{jiang2023cola}& \textcolor{blue}{$\pm$1.40}    &    \textcolor{blue}{$\pm$0.011}    &$\pm$1.31    &$\pm$0.011    &$\pm$1.36    &$\pm$0.013    &$\pm$1.30    &$\pm$0.010    &\textcolor{blue}{$\pm$1.31}    &$\pm$0.012    \\ \hline
MAV-Diff & 25.77      &  0.854      &   \textcolor{blue}{27.04}      &  \textcolor{blue}{0.875}      &   \textcolor{blue}{26.16}     &     \textcolor{blue}{0.872}    &       26.77   &     0.877    &   25.77      & \textcolor{blue}{0.865}\\ 
\cite{zhu2023make}&$\pm$1.42    &   $\pm$0.013   & \textcolor{blue}{$\pm$1.31}    & \textcolor{blue}{$\pm$0.010}    & \textcolor{blue}{$\pm$1.35}    & \textcolor{blue}{$\pm$0.013}    &$\pm$1.32    &$\pm$0.009    &$\pm$1.34    &\textcolor{blue}{$\pm$0.014}    \\ \hline
        \multirow{2}{*}{Riven-MCDM} & \textcolor{darkred}{\textbf{26.38}}  & \textcolor{darkred}{\textbf{0.883}} &  \textcolor{darkred}{\textbf{27.63}} & \textcolor{darkred}{\textbf{0.902}} & \textcolor{darkred}{\textbf{26.80}} & \textcolor{darkred}{\textbf{0.886}} & \textcolor{darkred}{\textbf{27.86}} & \textcolor{darkred}{\textbf{0.907}} & \textcolor{darkred}{\textbf{26.64}} & \textcolor{darkred}{\textbf{0.884}} \\ 
& \textcolor{darkred}{\textbf{$\pm$1.37}}  &  \textcolor{darkred}{\textbf{$\pm$0.011}} &    \textcolor{darkred}{\textbf{$\pm$1.26}} &    \textcolor{darkred}{\textbf{$\pm$0.008}}&    \textcolor{darkred}{\textbf{$\pm$1.35}} &    \textcolor{darkred}{\textbf{$\pm$0.011}} &    \textcolor{darkred}{\textbf{$\pm$1.29}} &    \textcolor{darkred}{\textbf{$\pm$0.009}} &   \textcolor{darkred}{\textbf{$\pm$1.30}} &    \textcolor{darkred}{\textbf{$\pm$0.012}}\\
\bottomrule
\end{tabular}
\end{adjustbox}
\end{table*}

\subsubsection{One-to-one MRI synthesis on BraTS2021} As shown in Table.\ref{Table1}, the quantitative results are obtained by using evaluation criteria peak signal-to-noise ratio (PSNR) and structural similarity (SSIM) index. Table.\ref{Table1} summarizes the quantitative results of one-to-one synthesis task. The diffusion-based model consistently improves upon GAN-based methods in PSNR and SSIM. Moreover, we outperform the prior diffusion-based method on a series of one-to-one synthesis tasks, thus confirming the superiority of deploying radiomics prompts and connecting the MambaTrans structure. The visualized synthesis results using BraTS2021 dataset are shown in Fig.\ref{fig4} and Fig.\ref{pix_int}. Our Riven-MCDM gains the best visual synthesis results. Moreover, by comparing the synthesis error maps, Riven-MCDM significantly improves the accuracy of tumor region synthesis.

\subsubsection{Many-to-One MRI Synthesis on BraTS2021}

To provide additional insight into our many-to-one MRI synthesis experiments, we present both quantitative and visualized results. As shown in Table~\ref{Table2}, the quantitative performance is evaluated using peak signal-to-noise ratio (PSNR) and structural similarity index (SSIM). Our diffusion-based model consistently outperforms GAN-based methods in both metrics, demonstrating its robustness and effectiveness. Additionally, our method surpasses prior diffusion-based models across various many-to-one synthesis tasks, confirming the superiority of incorporating radiomics prompts and the MambaTrans.

Figure~\ref{fig5} displays the visual synthesis results on the BraTS2021 dataset. Our Riven-MCDM model achieves the highest visual quality, with more accurate and realistic representations of tumor regions. The synthesis error maps further emphasize these improvements, showing a significant reduction in errors, especially in critical tumor areas. This enhanced performance highlights the ability of our model to generate reliable and clinically meaningful medical images, which is crucial for downstream clinical applications.

\begin{table}[t]
    \centering
     \caption{Quantitative comparison with SOTA methods concerning 3T MRI to 7T MRI synthesis and cross-modality synthesis on the 3T-7T MRI dataset. The criteria of PSNR and SSIM evaluated the performance and $\pm$ numbers mean the standard deviation.} \label{Table3}
\begin{adjustbox}{width=\linewidth}
\begin{tabular}{c| cr| cr| cr | cr  } 
\toprule
      \multirow{2}{*}{} & \multicolumn{2}{c|}{3T T1 $\rightarrow$ 7T T1} &  \multicolumn{2}{c|}{3T T2 $\rightarrow$ 7T T2} & \multicolumn{2}{c|}{3T T1$\rightarrow$3T T2} & \multicolumn{2}{c}{7T T1 $\rightarrow$ 7T T2}  \\ 
                         & PSNR$\uparrow$ & SSIM$\uparrow$ & PSNR$\uparrow$ & SSIM$\uparrow$ & PSNR$\uparrow$ & SSIM$\uparrow$ & PSNR$\uparrow$ & SSIM$\uparrow$ \\ \hline
pix2pix&  24.83      & 0.821        &    23.12      &   0.807       &   24.39       &  0.823        &   22.97       &     0.810     \\ 
\cite{lin2018conditional} &$\pm$1.23        &$\pm$0.015      &$\pm$1.38      &$\pm$0.018      &$\pm$1.23      &$\pm$0.013      &$\pm$1.36      &$\pm$0.023      \\ \hline
pGAN&     25.62   &    0.840     &     23.67     &    0.815      &   25.43       &    0.825      &  23.03        &   0.815       \\ 
\cite{dar2019image} &$\pm$1.24        &$\pm$0.012      &$\pm$1.36      &$\pm$0.016      &$\pm$1.20      &$\pm$0.013      &$\pm$1.36      &$\pm$0.021     \\ \hline
MM-GAN &    25.70    &    0.839     &    23.55      &    0.823      &     25.28     &    0.837      &  23.40        &    0.825      \\ 
\cite{sharma2019missing}&$\pm$1.22        &$\pm$0.011      &$\pm$1.38      &$\pm$0.016      &$\pm$1.20      &$\pm$0.012      &$\pm$1.35      &$\pm$0.020      \\ \hline
ResVit &    25.93    &   0.836      &    23.80      &  0.818        &    25.69      &   0.840       &    23.39      &   0.820       \\ 
\cite{dalmaz2022resvit}&$\pm$1.22        &$\pm$0.013      &$\pm$1.36     &$\pm$0.017      &$\pm$1.21      &$\pm$0.010      &$\pm$1.34      &$\pm$0.019      \\ \hline
LDM&  \textcolor{blue}{26.42}      &   \textcolor{blue}{0.855}      &   \textcolor{blue}{24.61}       &    \textcolor{blue}{0.825}      &    26.36      &    0.855      &      24.29    &   0.824       \\ 
\cite{rombach2022high} & \textcolor{blue}{$\pm$1.19}        & \textcolor{blue}{$\pm$0.009}      & \textcolor{blue}{$\pm$1.36}      &\textcolor{blue}{$\pm$0.015}     &$\pm$1.18      &$\pm$0.008      &$\pm$1.36      &$\pm$0.019      \\ \hline
CoLa-Diff &      26.37  &   0.847      &   24.47       &    0.821      &   26.40       &   0.852       &      \textcolor{blue}{24.30}    &    \textcolor{blue}{0.827}      \\ 
\cite{jiang2023cola}&$\pm$1.21        &$\pm$0.011      &$\pm$1.33      &$\pm$0.016      &$\pm$1.16      &$\pm$0.009      &\textcolor{blue}{$\pm$1.35}      &\textcolor{blue}{$\pm$0.020}     \\ \hline
MAV-Diff&     26.33   &  0.851       &   24.54       & 0.813         &  \textcolor{blue}{26.46}        & \textcolor{blue}{0.859}         &    24.08      &  0.815        \\ 
\cite{zhu2023make} &$\pm$1.20        &$\pm$0.010      &$\pm$1.35      &$\pm$0.015      &\textcolor{blue}{$\pm$1.18}      &\textcolor{blue}{$\pm$0.009}      &$\pm$1.33      &$\pm$0.018      \\ \hline
        \multirow{2}{*}{Riven-MCDM} & \textcolor{darkred}{\textbf{28.53}}& \textcolor{darkred}{\textbf{0.890}} & \textcolor{darkred}{\textbf{26.54}} & \textcolor{darkred}{\textbf{0.858}} & \textcolor{darkred}{\textbf{28.64}} & \textcolor{darkred}{\textbf{0.891}} & \textcolor{darkred}{\textbf{26.21}} & \textcolor{darkred}{\textbf{0.856}} \\ 
&\textcolor{darkred}{\textbf{$\pm$1.18}} & \textcolor{darkred}{\textbf{$\pm$0.008}} &\textcolor{darkred}{\textbf{$\pm$1.32}} & \textcolor{darkred}{\textbf{$\pm$0.015}}&\textcolor{darkred}{\textbf{$\pm$1.15}} & \textcolor{darkred}{\textbf{$\pm$0.008}} &\textcolor{darkred}{\textbf{$\pm$1.33}} & \textcolor{darkred}{\textbf{$\pm$0.017}}\\
\bottomrule
\end{tabular}
\end{adjustbox}
\end{table}

\begin{table*}[!htbp]
    \centering
     \caption{Quantitative results of ablation studies concerning one-to-one cross-modality synthesis on the BraTS2021 dataset and 3T-7T MRI dataset. PSNR and SSIM evaluated the performance and $\pm$ numbers are the standard deviation.} \label{Table4}
\begin{adjustbox}{width=0.8\linewidth}
\begin{tabular}{c| cr| cr| cr | cr | cr } 
\toprule
& \multicolumn{6}{c|}{One-to-one synthesis on BraTS2021} &\multicolumn{4}{c}{3T$\rightarrow$7T synthesis on 3T-7T dataset}\\
\cline{2-7}
\cline{8-11}
      \multirow{2}{*}{} & \multicolumn{2}{c|}{T1 $\rightarrow$ Flair} &  \multicolumn{2}{c|}{T1 $\rightarrow$ T1ce} & \multicolumn{2}{c|}{T2 $\rightarrow$ Flair} & \multicolumn{2}{c|}{3T T1 $\rightarrow$ 7T T1} & \multicolumn{2}{c}{3T T2 $\rightarrow$ 7T T2} \\ 
                         & PSNR$\uparrow$ & SSIM$\uparrow$ & PSNR$\uparrow$ & SSIM$\uparrow$ & PSNR$\uparrow$ & SSIM$\uparrow$ & PSNR$\uparrow$ & SSIM$\uparrow$ & PSNR$\uparrow$ & SSIM$\uparrow$ \\ \hline
$w/o$ radiomics &25.10   &  0.867     &  25.30      &  0.871      &   25.65     &  0.865       &   26.51      &   0.860     &    24.84   & 0.828\\ 
prompt & $\pm$1.36   &    $\pm$0.017    &$\pm$1.43    &$\pm$0.013    &$\pm$1.30    &$\pm$0.013    &$\pm$1.22   &$\pm$0.010    &$\pm$1.35    &$\pm$0.018  \\ \hline
$w/$ text &    25.13   &  0.868     &  25.33      &  0.871      &   25.62     &  0.862       &   26.47      &   0.858     &    24.80   & 0.825\\ 
prompt &$\pm$1.35   &    $\pm$0.015    &$\pm$1.41    &$\pm$0.010    &$\pm$1.30    &$\pm$0.014    &$\pm$1.23   &$\pm$0.009    &$\pm$1.36    &$\pm$0.018  \\ \hline
$w/$ 3D& 25.37  &  0.872      &   25.94    &   0.878    &    26.03   &  0.873    &  27.30      &  0.866  &    25.34     & 0.836\\ 
conv block&$\pm$1.37    &    $\pm$0.013    &$\pm$1.40    &$\pm$0.008    &$\pm$1.30   &$\pm$0.012    &$\pm$1.22   &$\pm$0.010    &$\pm$1.34    &$\pm$0.016    \\ \hline
$w/$ swin&      \textcolor{blue}{25.53}  &    \textcolor{blue}{0.879}     &   \textcolor{blue}{26.02}    &   \textcolor{blue}{0.879}    &    \textcolor{blue}{26.33}    &    \textcolor{blue}{0.877}   &    \textcolor{blue}{28.12}    &   \textcolor{blue}{0.875}  &     \textcolor{blue}{26.13}   & \textcolor{blue}{0.847}\\ 
transformer &\textcolor{blue}{$\pm$1.40}   &    \textcolor{blue}{$\pm$0.014}     & \textcolor{blue}{$\pm$1.38}    & \textcolor{blue}{$\pm$0.009}     & \textcolor{blue}{$\pm$1.30}     & \textcolor{blue}{$\pm$0.011}   & \textcolor{blue}{$\pm$1.19}    & \textcolor{blue}{$\pm$0.010}    & \textcolor{blue}{$\pm$1.35}     & \textcolor{blue}{$\pm$0.015}    \\ \hline
        \multirow{2}{*}{Riven-MCDM} & \textcolor{darkred}{\textbf{25.68}}  & \textcolor{darkred}{\textbf{0.880}} &  \textcolor{darkred}{\textbf{26.69}} & \textcolor{darkred}{\textbf{0.884}} & \textcolor{darkred}{\textbf{26.73}} & \textcolor{darkred}{\textbf{0.885}} & \textcolor{darkred}{\textbf{28.53}} & \textcolor{darkred}{\textbf{0.890}} & \textcolor{darkred}{\textbf{26.54}} & \textcolor{darkred}{\textbf{0.858}} \\ 
&\textcolor{darkred}{\textbf{$\pm$1.32}}  &  \textcolor{darkred}{\textbf{$\pm$0.012}}&    \textcolor{darkred}{\textbf{$\pm$1.38}} &    \textcolor{darkred}{\textbf{$\pm$0.008}} &    \textcolor{darkred}{\textbf{$\pm$1.28}} &    \textcolor{darkred}{\textbf{$\pm$0.012}} &    \textcolor{darkred}{\textbf{$\pm$1.18}}&    \textcolor{darkred}{\textbf{$\pm$0.008}} &    \textcolor{darkred}{\textbf{$\pm$1.32}} &    \textcolor{darkred}{\textbf{$\pm$0.015}}\\
\bottomrule
\end{tabular}
\end{adjustbox}
\end{table*}

\subsubsection{3T-to-7T \& T1-to-T2 MRI synthesis}

\begin{figure*}[htbp]
\center
\includegraphics[width=0.85\textwidth]{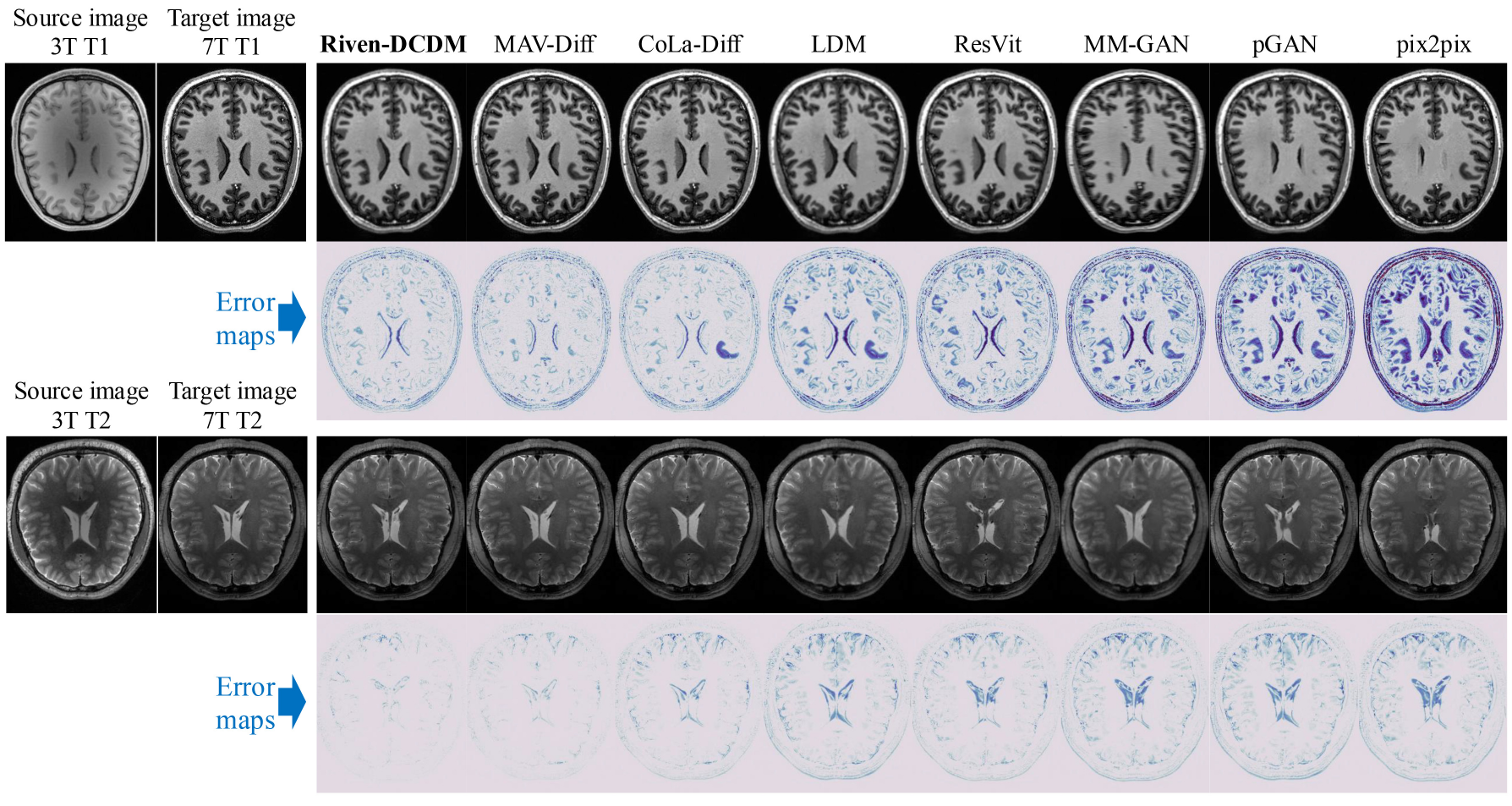}
\caption{Results for 3T MRI to 7T MRI synthesis on the 3T-7T MRI dataset. The proposed Riven-MCDM outperforms the other compared methods for 3T-7T MRI synthesis.}
\label{fig6}
\end{figure*}

The quantitative results of performance comparison on the 3T-7T MRI dataset are shown in Table.\ref{Table3}. The diffusion-based model consistently improves upon GAN-based methods in PSNR and SSIM. Our Riven-MCDM outperforms the other compared methods. The visualized synthesis results are shown in Fig.\ref{fig6}. The synthetic image obtained by our method comprehensively improves the synthetic details of the image at the visual level. All these experimental results proved the superiority of Riven-MCDM for 3T-to-7T MRI image synthesis.

\begin{table*}[h]
\centering
\caption{Quantitative comparison with domain shift of collection centers concerning Flair to T1 modality synthesis.}
\begin{adjustbox}{width=0.8\linewidth}
\begin{tabular}{ c cc c cc c}
\toprule
\multirow{2}{*}{PCT of training subjects}  & \multicolumn{2}{c}{PSNR for test data}&& \multicolumn{2}{c}{SSIM for test data}     \\
\cline{2-3}\cline{5-6}
   &  UPENN-GBM & TCGA-GBM & &UPENN-GBM &   TCGA-GBM     \\
\toprule
30\% UPENN-GBM \& 70\% TCGA-GBM & 25.97 & 26.30 && 0.878 &0.883\\
\bottomrule
50\% UPENN-GBM \& 50\% TCGA-GBM & 26.33 & 26.37 && 0.882& 0.886\\
\bottomrule
70\% UPENN-GBM \& 30\% TCGA-GBM &26.41&26.06&&0.886& 0.885\\
\bottomrule
\end{tabular}
\end{adjustbox}
\label{T3}
\end{table*}

\begin{table*}[htbp]
\centering
\caption{Quantitative comparison with domain shift of tumors concerning Flair to T1 modality synthesis.}
\begin{adjustbox}{width=0.8\linewidth}
\begin{tabular}{ c cc c cc c}
\toprule
\multirow{2}{*}{PCT of training subjects}  & \multicolumn{2}{c}{PSNR for test data}&& \multicolumn{2}{c}{SSIM for test data}     \\
\cline{2-3}\cline{5-6}
   &  TCGA-LGG & TCGA-GBM & &TCGA-LGG &   TCGA-GBM     \\
\toprule
30\% TCGA-LGG \& 70\% TCGA-GBM & 26.21 & 26.36 && 0.884 & 0.887\\
\bottomrule
50\% TCGA-LGG \& 50\% TCGA-GBM & 26.37 & 26.44 && 0.887 & 0.890\\
\bottomrule
70\% TCGA-LGG \& 30\% TCGA-GBM & 26.43 & 26.31 && 0.891 & 0.883\\
\bottomrule
\end{tabular}
\end{adjustbox}
\label{T4}
\end{table*}

\begin{figure}[htbp]
\center
\includegraphics[width=0.45\textwidth]{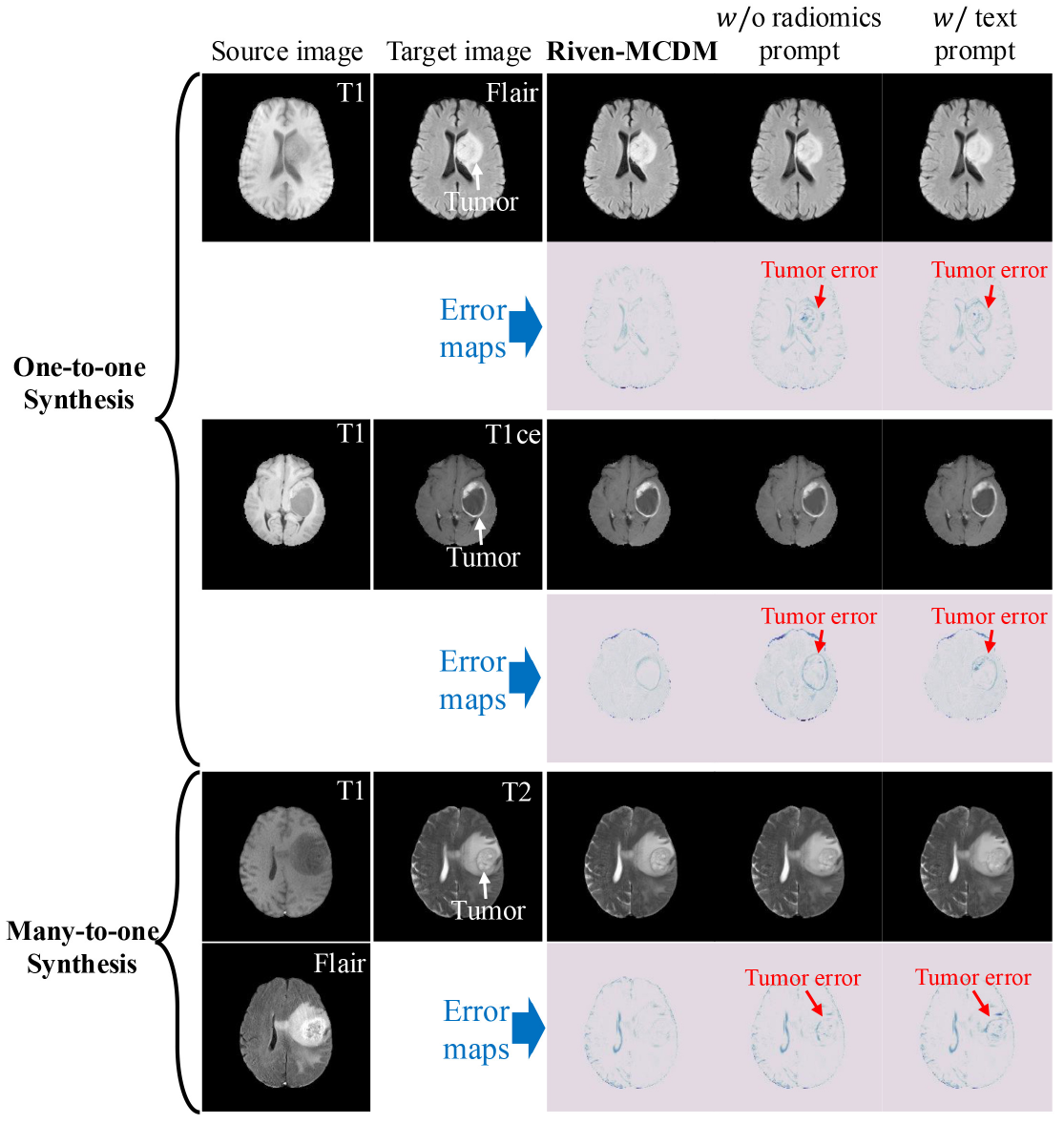}
\caption{Visualized synthesis results for ablation study. Riven-MCDM outperforms approaches of the $w/o$ radiomics prompt and the $w/$ text prompt. There is a visible improvement in the area of tumor synthesis for Riven-MCDM.}
\label{figA2}
\end{figure}

\begin{figure}[htbp]
\center
\includegraphics[width=0.37\textwidth]{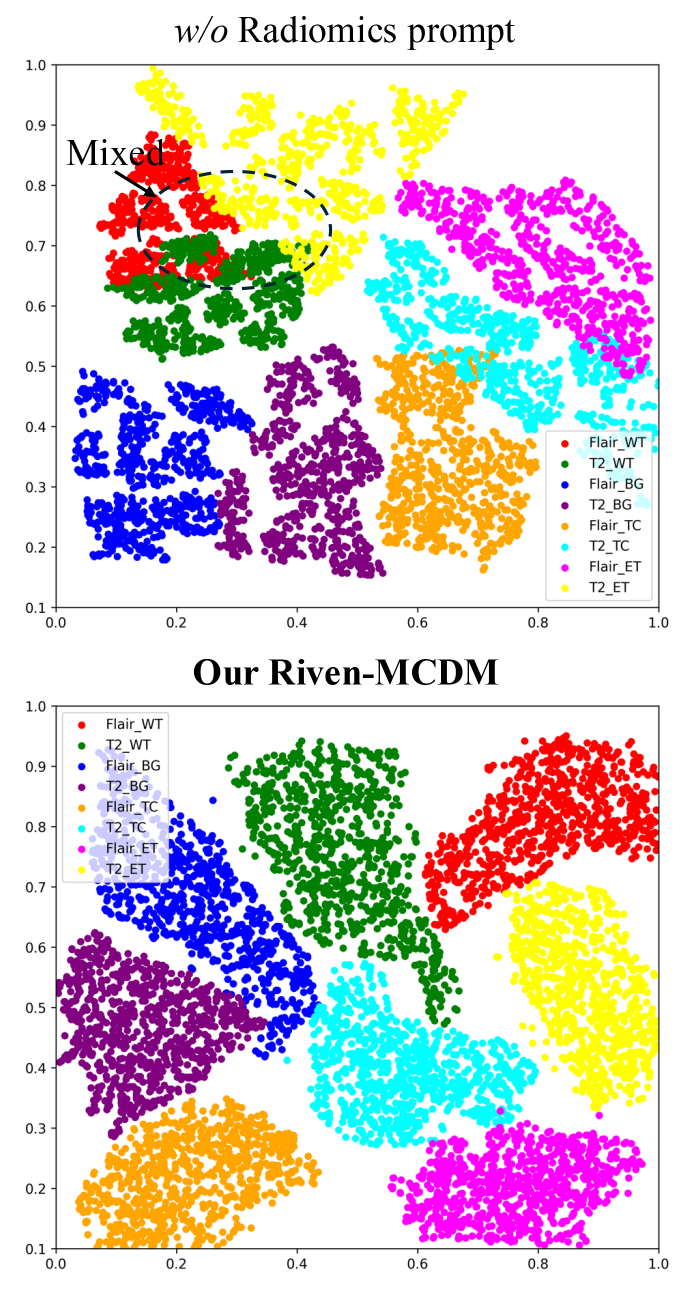}
\caption{Comparison of feature distributions with and without radiomics prompts. Our Riven-MCDM with radiomics prompts demonstrates more distinct and well-separated feature clusters.}
\label{Distribution}
\end{figure}

\subsection{Ablation studies}

\subsubsection{Ablation study of radiomics prompt}
We did a comparison between using our radiomics prompt, without the radiomics prompt (image conditioning only), and with the fixed text prompt. We adopted a recently popular medical text prompt template "An MRI of a brain tumor" for the comparison \cite{liu2023clip}. Where the latent representation of the text prompt is yielded by fine-tuning the pre-trained CLIP text-encoder, which is the SoTA choice of the embedding medical prompt \cite{liu2023clip}. The cross-attention layer is utilized for the latent representation embedding. The quantitative results of the ablation study for radiomics prompts are shown in Table.\ref{Table4}, which indicates that both PSNR and SSIM values decreased when removing radiomics prompts and replacing radiomics prompts with a fixed text. Thus, our proposed radiomics prompts outperform both compared approaches of using image conditioning only and using the fixed text prompt.

To further evaluate the impact of radiomics prompt, the visualized results are displayed in Fig.\ref{figA2}. We compared three configurations: without radiomics prompts, using a generic medical text prompt ("An MRI of a brain tumor"), and employing our Riven-MCDM (with radiomics prompts). The synthesis results clearly demonstrate that Riven-MCDM, when enhanced with radiomics prompts, yields superior performance, particularly in tumor region synthesis. In the comparison, the model without prompts failed to generate precise anatomical details, and the generic text prompt provided only marginal improvements. In contrast, our radiomics-driven approach significantly enhanced tumor region representation, delivering more detailed and accurate synthesis results. These findings underscore the critical role of radiomics prompts in providing semantic and statistical guidance, which leads to improved synthesis fidelity and clinical relevance.

We also compared feature distributions with and without radiomics prompts (in Fig.\ref{Distribution}). It illustrates the distribution of decoder features after dimensionality reduction using t-SNE. These features were selected from the synthetic Flair and T2 tasks, highlighting how the model represents different anatomical and tumor characteristics in these modalities. The top panel shows the feature distribution $w/o$ radiomics prompts, revealing significant feature confusion, particularly with a noticeable overlap between the Flair\_WT, T2\_WT, and T2\_ET regions. This confusion may result in unclear representation of tumor and anatomical structures, especially across the three tumor subregions: whole tumor (WT), tumor core (TC), and enhancing tumor (ET). These subregions are defined based on the BraTS2021 dataset \cite{baid2021rsna} tumor region labels. In contrast, the bottom panel demonstrates the feature distribution with radiomics prompts, where feature clusters are more distinct and well-separated, indicating that radiomics prompts enhance feature differentiation and synthesis reliability. This improvement is crucial in clinical applications, allowing for a more accurate representation of anatomical features and tumor regions.

{\itshape{\textbf{Discussion of radiomics prompts:}}}  Compared to other methods, Riven-MCDM improves tumor region synthesis with the help of radiomics prompts. This is because the mapping between different modalities is highly non-linear in tumor region compared to the normal region. In the process of medical image modeling, non-linear mapping learning of tumor regions is easily influenced by normal tissues. As the results show, the synthetic errors of other methods are mainly concentrated in the tumor region. This verifies our hypothesis that the rich tumor semantic information provided by radiomics prompt can effectively improve medical image synthesis and increase the reliability of the synthesized image, especially in the tumor region. Quantitative analysis of ablation studies proved radiomics contributes to medical image synthesis.

\subsubsection{Evaluation of MCCS for uncertainty estimation}
\begin{figure}[t]
\center
\includegraphics[width=0.45\textwidth]{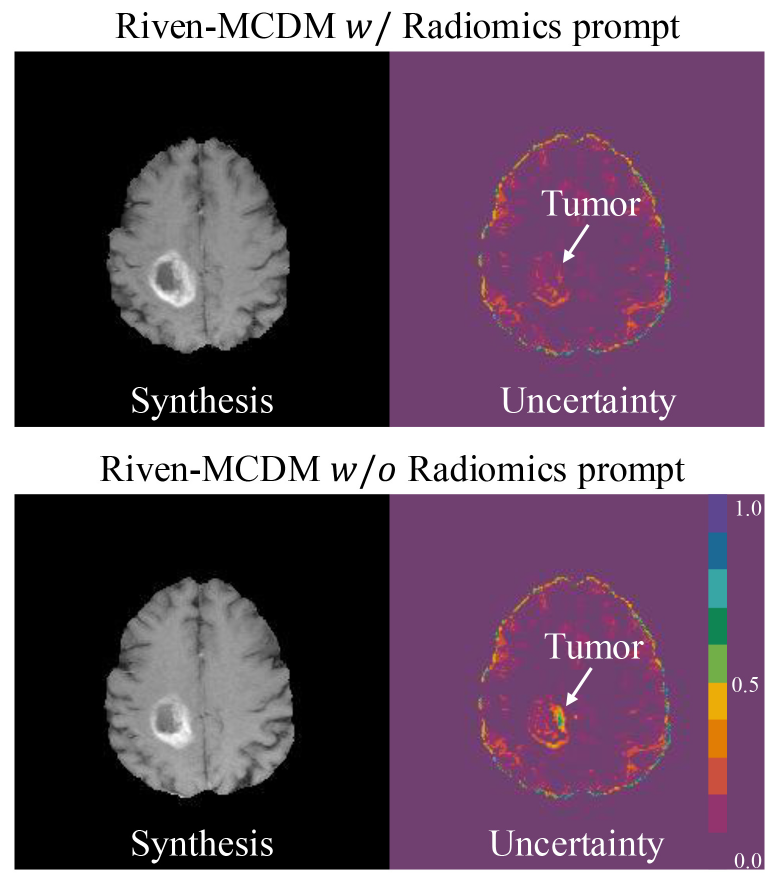}
\caption{T2 to T1ce synthetic results and uncertainty maps for Riven-MCDM with radiomics prompt (top) and Riven-MCDM without radiomics prompt (bottom).}
\label{UM}
\end{figure}

\begin{figure*}[ht]
\center
\includegraphics[width=0.9\textwidth]{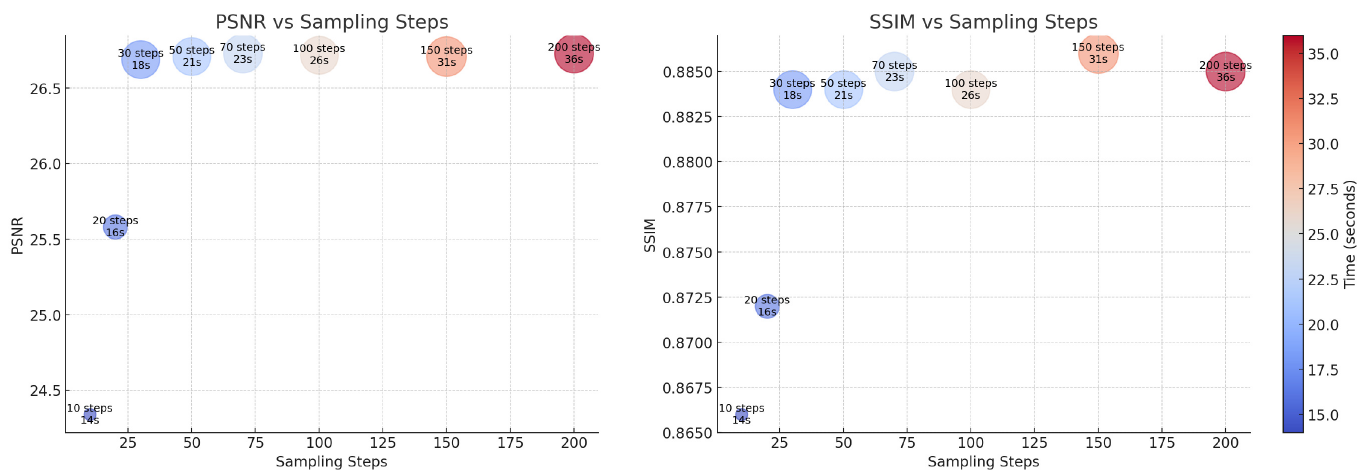}
\caption{Analysis of the impact of the compressed sampling step on performance (i.e., PSNR on the left and SSIM on the right) and inference time on the T1 to T1ce synthesis.}
\label{SamplingSpeed}
\end{figure*}

We showed the uncertainty maps yielded by Riven-MCDM with radiomics prompt and $w/o$ radiomics prompt respectively in Fig.\ref{UM}, which proved MCCS achieved uncertainty quantification in the diffusion model. Besides, the uncertainty maps indicated embedding radiomics prompt improves the confidence for tumor region synthesis. The introduced MCCS provides insights into the reliability of the synthesis. Besides, we also discussed the impact of compressed sampling step setting on performance and inference time (in Fig.\ref{SamplingSpeed}). We can identify the optimal balance (i.e., 30 steps for sampling) between computational cost and output quality by analyzing the relationship between sampling steps, performance metrics (PSNR and SSIM), and inference time. This helps make informed decisions about the trade-offs in deploying the method.

\subsubsection{Ablation study of vision Mamba}
We compared the vision Mamba block, 3D conv block, and swin transformer. Specifically, the 3D Conv block from \cite{cciccek20163d} and the Swin Transformer from \cite{tang2022self} were used to replace the Vision Mamba block in our ablation study. The quantitative results of this ablation study are shown in Table.\ref{Table4}. Both values of SSIM and PSNR decreased when using 3D conv block and swin transformer. Extensive experiment results yielded from various synthesis tasks indicated that the vision Mamba block outperforms the 3D conv block and swin transformer for vision feature modeling. The ability of vision Mamba block to capture long-range dependencies contributes to medical image synthesis. Furthermore, with 30 steps of compressed sampling, our inference time is 18 seconds/subject, which is about 2.5 times faster than 42 seconds using the swin transformer block.

\subsection{Realistic distribution shifts}

To assess the robustness of our model under realistic distribution shifts, we conducted experiments on the BraTS2021 dataset, leveraging two centers (TCGA and UPENN) and two types of tumors: Glioblastoma (GBM) and Low-Grade Glioma (LGG). Specifically, we evaluated the performance under three different percentages (PCT) of training subjects from each domain: 30\%, 50\%, and 70\%.

As detailed in Tables~\ref{T3} and~\ref{T4}, our Riven-MCDM model demonstrates remarkable stability in PSNR and SSIM scores, even when subjected to significant domain shifts. For GBM tumors, the PSNR scores range from 25.97 to 26.41 for UPENN-GBM and 26.06 to 26.37 for TCGA-GBM, while SSIM scores remain consistently high, between 0.878 and 0.886 for UPENN-GBM and 0.883 and 0.886 for TCGA-GBM. Similarly, for LGG tumors, PSNR scores vary from 26.21 to 26.43 for TCGA-LGG, with SSIM scores consistently above 0.884. This stability is largely attributed to the radiomics prompts, which provide domain-invariant geometrical properties, ensuring that our model maintains high synthesis quality across diverse and challenging settings. These findings underline the efficacy of our approach in handling clinical scenarios where domain shifts are prevalent, thereby supporting its potential for broader clinical applicability.

\section{Discussion and future work}
The Riven-MCDM introduces a novel approach to improve the reliability of medical image synthesis by leveraging clinically focused radiomics prompts and MCCS for uncertainty quantification. This innovation addresses key challenges in medical imaging, such as the scarcity of expressive text prompts and the need for reliable uncertainty estimation. By embedding radiomics prompts, the model provides semantically rich prior knowledge, significantly improving the accuracy of tumor region synthesis, a task often hindered by the complexity of medical data.

The MambaTrans architecture further enhances the Riven-MCDM capability by capturing long-range dependencies in medical images, outperforming traditional methods like 3D convolutions and Swin Transformers. This architectural innovation, combined with the efficiency of MCCS, ensures that the model maintains fast sampling speeds while delivering high-quality synthetic images.

Clinically, Riven-MCDM has the potential to enhance diagnostic accuracy and expand medical datasets for downstream tasks. Its ability to generate reliable synthetic images with quantified uncertainty makes it a valuable tool for both research and clinical practice, particularly in oncology, where precise tumor representation is crucial. This study not only advances medical image synthesis but also provides a robust framework for future innovations in the field.

To further strengthen the generalization capability under limited datasets, future research will focus on expanding dataset diversity, incorporating broader anatomical structures, and imaging variations. Additionally, advanced methodological strategies (including targeted data augmentation, self-supervised learning, and novel regularization techniques) will be explored to improve robustness against dataset constraints further. These enhancements aim to ensure more reliable performance across diverse clinical scenarios while maintaining high-quality medical image synthesis.

Moreover, addressing specific limitations and expanding upon current capabilities will be integral to future research. Future studies will explore automated segmentation techniques or end-to-end frameworks that directly learn radiomics-like embeddings from raw medical images, thereby reducing the reliance on manual annotations. Expanding the model to additional medical imaging modalities, such as CT, ultrasound, or histopathology, will also be essential to confirm robustness and enhance clinical applicability. Investigating lighter or modular variants of the MambaTrans architecture will help streamline implementation and promote widespread adoption. Further research will also examine hybrid prompt learning strategies, combining radiomics with learned representations or textual descriptors, to enhance flexibility and semantic richness. Rigorous calibration studies employing methods such as Bayesian neural networks or confidence-weighted losses will be pursued to further validate and calibrate uncertainty outputs. Finally, systematic reader studies involving radiologists and clinical experts will be conducted to validate the clinical utility, visual fidelity, and interpretability of synthesized images and uncertainty maps, thereby strengthening the practical impact of the Riven-MCDM approach.

\section{Conclusion}
In this study, we propose the Riven-MCDM for medical image synthesis, which provides a reliable way to improve the synthesis of specific anatomy or lesions under the radiomics prompts. The innovative MCCS maintains a high sampling speed of diffusion model while providing valuable information about the uncertainty of the synthesis, which provides insights into the reliability of the synthesis. The introduced MambaTrans captures long-range dependencies in 3D medical image volumes and models paired image-radiomics conditions with cross-attention. Extensive experiments on benchmark datasets (e.g., BraTS 2021 and 3T-7T MRI) proved the superiority of using radiomics prompts, which has great application potential in downstream tasks. The comparison results proved that Riven-MCDM outperforms the other SoTA methods for medical image synthesis.

\section*{References}
\bibliographystyle{IEEEtran}
\bibliography{mybibfile}

\end{document}